\documentclass[reprint,aps,amsfonts,amssymb,floatfix,onecolumn,superscriptaddress,notitlepage]{revtex4-2}

\usepackage[T1]{fontenc}
\usepackage[utf8]{inputenc}
\usepackage{enumerate}
\usepackage[toc,page]{appendix}
\usepackage{graphicx}
\usepackage{amsmath}
\usepackage{amsfonts}
\usepackage{amssymb}
\usepackage{mathtools}
\usepackage{multirow}
\usepackage{bm,hyperref,cleveref,xcolor,tabularx,booktabs,lmodern}
\usepackage[activate={true,nocompatibility},final,tracking=true,kerning=true,spacing=true,factor=1100,stretch=10,shrink=10]{microtype}

\newcommand{\beq}{\begin{eqnarray}}
\newcommand{\eeq}{\end{eqnarray}}
\let\epsilon\varepsilon
\let\eps\epsilon
\hypersetup{
    colorlinks=true,        
    linkcolor=blue!70!black, 
    citecolor=green!70!black, 
    urlcolor=red!70!black   
}

\begin{document}
\title{Beyond Additivity:\\ Mean-Field Kinetic Theory of Multi-body Interactions in Active Matter}\thanks{This is the accepted postprint of an article published in \textit{Fluids} \textbf{11}, 311 (2026), available at \url{https://doi.org/10.3390/fluids11120311}. Licensed under Creative Commons Attribution 4.0 International (CC BY 4.0).}

\author{Arabinda Bera}
\author{Horst-Holger Boltz}
\email{horst-holger.boltz@uni-greifswald.de}
\author{Thomas Ihle}
\affiliation{Institute for Physics,
Greifswald University, Greifswald, Germany}

\begin{abstract}In biological active matter, orientational responses to neighbors can saturate, motivating non-additive interactions normalized by the instantaneous neighbor number. This constitutes a type of non-additive interaction that poses a substantial challenge to the kinetic theory of complex fluids. We derive a mean-field kinetic equation for a two-dimensional continuous-time model of self-propelled particles  with degree-normalized alignment interactions by organizing the $N$-particle Fokker--Planck interaction term into fixed-neighbor-number classes before applying molecular chaos. This gives rise to an effective coupling that depends on the mean occupancy formalizing the cross-over to intuitive limits at low and high densities. We show that the transient relaxation behavior agrees quantitatively with agent-based simulations in parameter regions where molecular chaos is expected to hold, in particular at high rotational noise. For the flocking transition, we extend the previously reported high-density threshold to finite neighbor number, with simulations reproducing the overall crossover. A linear stability analysis of the homogeneous ordered state shows that, in reduced units, the normalization enters only through the logarithmic derivative of the effective coupling with respect to density. The long-wavelength instability of additive models is therefore independent of density, whereas for normalized interactions the unstable window shrinks with increasing density, so that the two cannot be mapped onto each other even at the mean-field level.
\end{abstract}

\maketitle

\section{Introduction}
Kinetic theory was developed to derive the properties of gases, liquids and plasmas from the microscopic dynamics of its constituents~\cite{chapman,Balescu1997,Villani2002,hansen2013,Dorfman2021}. Its methodology, the systematic derivation of statistical theory from first principles, has since been extended to systems that are far from molecular fluids such as granular gases~\cite{Goldhirsch2003,BrilliantovPoeschel}, inertial active liquids with collisional dissipation~\cite{Mayo2026}, traffic~\cite{PrigogineHerman1971,Helbing2001}, socio-economic models~\cite{Pareschi,During2024}, and coarse-grained solvent simulations~\cite{Malevanets1999}. As varied as works in these directions are, they almost always share the assumption that the interactions in the system are pairwise additive, that is the interaction rule can be decomposed into independent pair collisions. For molecular fluids this is a controlled approximation with very rare exceptions such as the Axilrod-Teller~\cite{Axilrod} interaction which can be incorporated as corrections. In fact, the Boltzmann equation as the most notorious kinetic equation is built on an explicit assumption of binary collisions~\cite{Kreuzer1981,Villani2002}.

Coarse-grained descriptions, however, do not in general inherit pairwise additivity. Marginalizing over microscopic degrees of freedom produces effective interactions of all orders, even when the underlying interactions are pairwise~\cite{louis2002,likos,rudzinski2015}. Non-additive rules also appear by construction in mesoscale simulation methods for fluids. In multi-particle collision dynamics (MPCD), the velocities of all particles in a cell are rotated relative to the cell-averaged velocity~\cite{Malevanets1999,Gompper2009}. This interaction is not additive, and the transport coefficients of the model depend explicitly on the statistics of the fluctuating cell occupation~\cite{Ihle2005,Gompper2009}. Active matter is a field of rising importance in which fluid descriptions are applied in this broader sense, and many active systems naturally give rise to non-additive interactions.

Active matter comprises units that continuously consume energy to drive their own motion or exert forces on their surroundings, keeping the system out of equilibrium at the microscopic level \cite{Ramaswamy2010,Menzel2015,Soto2024,teVrugt2024}. Examples range from bird flocks \cite{Ballerini2008} and animal herds \cite{Couzin2005} to active gels, migrating cells, motile bacteria, motor-driven cytoskeletal filament, and vibrated polar disks \cite{Marchetti2013,Schaller2010,Ballerini2008,Deseigne2010}. Suspensions of active particles form a prominent class of complex fluids, in which activity can produce strongly non-Newtonian behavior, from shear thinning to an apparent viscosity that vanishes in suspensions of swimming bacteria~\cite{Marchetti2013,Saintillan2018,Lopez2015}. Kinetic theories of such suspensions predict generic instabilities of both aligned and isotropic states~\cite{Saintillan2008} Even dry systems without a solvent, such as the one considered here, are described by hydrodynamic equations whose transport coefficients and constitutive terms follow from the microscopic interaction rules. Across these scales, local interactions can coordinate individual motion and give rise to collective motion with long-range orientational order. These local interactions are effective and, therefore, display a much larger variety with respect to the appropriate mathematical modeling than molecular liquids. In particular, this gives rise to interactions that are non-reciprocal, have memory or delay and are non-additive, for example anything arising from sensory perception (such as vision) will generally show saturation effects. For bird flocks, it has been argued that this gives rise to a fixed number of interaction partners~\cite{Ballerini2008}. Vicsek-type models with such metric-free interactions differ qualitatively from their metric counterparts and, in particular, do not form density bands~\cite{Ginelli2010metric,Peshkov2012,Chou2012}. In schools of fish, trajectory data could not be modeled by pairwise interactions~\cite{Katz2011}. Highly controlled experiments on single-fish in virtual-reality environments show a dominance of a fixed number of the most influential neighbors similar to the findings in bird flocking~\cite{Kang2026}. Similarly, interactions based on vision, consensus finding or quorum sensing are manifestly non-additive~\cite{Sumpter2009,Pearce2014,Bauerle2018,Bastien2020}, for instance when the motility responds to the number of perceived neighbors~\cite{Lavergne2019} or when the interaction is restricted to a vision cone~\cite{Barberis2016}. A workhorse model in the field and seminal example for the emergence of new physics in active matter is the Vicsek model, which demonstrated that self-propulsion, local orientational alignment, and noise are sufficient to generate collective order \cite{Vicsek1995}. This minimal framework has motivated extensive theoretical~\cite{Woo2026,Spera2024,Myin2026}, numerical~\cite{Paul2021,Bera2022,Bera2023} and experimental research~\cite{Ballerini2008,wagner2026} on collective motion in living and artificial active systems \cite{Ginelli2016}. 

In the standard Vicsek model~\cite{Vicsek1995}, headings are updated at discrete time intervals to the mean direction of all particles within the interaction range, including the particle itself. In continuous-time models, orientations instead evolve under angular torques, often with sinusoidal couplings analogous to those of $XY$ spins or Kuramoto oscillators~\cite{chate2020}. The torques exerted by the neighbors can either be summed, $\dot\theta_i \propto \sum_{j}\sin(\theta_j-\theta_i)$, or divided by the number $n_i$ of particles within the interaction range, which mimics the averaging of the original model but renders the interaction non-additive. These models share the basic mechanism of local alignment, but their dynamical and ordering properties need not coincide~\cite{Ihle2011,Ihle2016,Chepizhko2021}. Continuous-time torque models also permit anti-alignment through a negative coupling, allowing the same framework to explore both the promotion and suppression of polar order~\cite{grossmann_14,grossmann_15,kreienkamp_22,chatterjee_23, escaff2024, das2024, escaff2024b, Boltz2024_entropy,escaff2025, boltz2025}.

Several complementary theoretical approaches describe the collective behavior of such systems. Toner--Tu hydrodynamics describes the long-wavelength dynamics through equations for collective fields constructed on symmetry grounds~\cite{toner1998,Toner2024}, whereas kinetic approaches derive coarse-grained equations from the microscopic dynamics. The latter include Boltzmann and Boltzmann-like theories based on dilute binary encounters~\cite{bertin2006,bertin2009,Mihatsch2025}, including their direct numerical solution~\cite{Thuroff2014}, Enskog-type theories retaining simultaneous multiparticle interactions~\cite{Ihle2011,Ihle2016}, and Landau theories based on weak-coupling expansions~\cite{Boltz2024_entropy,Patelli2021}. Ring-kinetic approaches explicitly retain pair correlations and can incorporate higher-order correlations through additional closures~\cite{kursten2021}. Fluctuating kinetic theory and fluctuating hydrodynamics, in the spirit of the Dean--Kawasaki equation~\cite{Dean1996,illien}, additionally retain the fluctuations arising from the finite number of particles~\cite{Feliachi2022}. In the limit of a fully connected model, correlations can be considered to all orders~\cite{steinhofel2026}.  For continuous-time Langevin dynamics, integrating the $N$-particle Fokker--Planck equation over $N-s$ particles yields the exact evolution equation for the $s$-particle distribution. Pairwise additive interactions couple this equation only to the $(s+1)$-particle distribution, forming the Bogoliubov--Born--Green--Kirkwood--Yvon (BBGKY) hierarchy~\cite{Balescu1997}. With instantaneous neighbor normalization, this structure is lost: already the one-particle equation involves the probability of finding exactly $k$ particles in the interaction range, and thereby distribution functions of all orders.

The consequences of non-additivity have been explored mostly for the discrete-time Vicsek model. Its update rule aligns each particle with the direction of the summed velocities of its neighbors, which depends neither on their number nor on the magnitude of their mean polarization. Large-scale simulations established that its transition to collective motion is discontinuous albeit displaying enormous finite-size effects, with dense ordered bands traveling through a disordered background~\cite{gregoire2004,chate2008}, a scenario now understood as microphase separation~\cite{solon2015}; very large systems additionally show a cross-sea phase of crossing density waves~\cite{kursten2020}. Kinetic theories of this model have followed two routes. Boltzmann approaches restricted to binary collisions, for which the averaging is trivial, yield hydrodynamic equations with a continuous mean-field transition and a longitudinal instability of the homogeneous ordered state near threshold, and admit solitary-wave solutions resembling the bands~\cite{bertin2006,bertin2009}. Enskog-type theory, which builds on a phase-space approach previously applied to MPCD, instead starts from the exact Chapman--Kolmogorov equation and retains the multi-particle averaging of the Vicsek rule under molecular chaos, so that it is not restricted to low density~\cite{Ihle2011,Ihle2014}. Its numerical solution shows soliton-like invasion waves with hysteresis, which turn the mean-field transition first order~\cite{Ihle2013}, and its large-density limit shows that the ordered state restabilizes closer to threshold as the density increases~\cite{Ihle2015}. The relation between the two routes, and the role of quantitative agreement with the microscopic model, have been debated~\cite{Bertin2014,Ihle2014reply,pismen}. At the hydrodynamic level, the longitudinal instability is driven by the coupling between local density and polar order (density--order coupling), since the linear alignment coefficient changes sign at a density-dependent threshold~\cite{bertin2009,Mishra2010,Caussin2014}. The resulting equations generically possess nonlinear traveling solutions, from periodic density waves to solitary bands, whose shapes follow from a mapping onto the motion of a particle in a potential~\cite{Caussin2014}. These solutions form a continuous family describing both phase and microphase separation, and the selection of the observed band patterns has been attributed to fluctuations~\cite{solon2015pre}.
 
For continuous-time models, both additive torques~\cite{Peruani2008,Farrell2012,Martin2018} and normalized torques~\cite{Degond2008,Chepizhko2013} have been used, largely out of convenience, with additive interactions preferred for analytical treatments and non-additive ones for numerical schemes~\cite{Chepizhko2021}. The implicit assumption that only the polar symmetry of the interaction matters was challenged by Chepizhko et al.~\cite{Chepizhko2021}. Normalization breaks the action--reaction symmetry, the interaction becomes non-reciprocal, since the torque of $j$ on $i$ carries a factor $1/n_i$ and the reverse torque a factor $1/n_j$, so that the interactions no longer conserve the sum of the angular velocities. At the mean-field level, additive torques produce a critical noise that grows linearly with density, whereas replacing $n_i$ by its mean renders the threshold density independent, $D_r^c/\Gamma=1/2$. In simulations with periodic boundaries, both variants develop long-range polar order, but only the normalized one shows the sharpening transition and the traveling bands of the Vicsek model, while additive torques produce strongly correlated moving clusters instead. In circular confinement with reflecting walls, the normalized model shows quasi-long-range order, while the additive one appears disordered~\cite{Chepizhko2021}.  Finally, the density-independent mean-field threshold fails at low density, where simulations of both variants show a critical noise that increases with density~\cite{Chepizhko2021}. As we show below, retaining the fluctuating normalization rather than replacing it by its mean removes most of this discrepancy.

Inspired by Enskog-type theories for the discrete-time Vicsek model~\cite{Ihle2011,Ihle2016}, we derive a mean-field kinetic equation for continuous-time dynamics with neighbor-normalized sinusoidal torques. Starting from the $N$-particle Fokker--Planck equation, we group the one-particle interaction term by the instantaneous number of neighbors before applying molecular chaos, retaining the fluctuating normalization rather than replacing it by its mean. Within this closure, the normalization enters only through the probability of finding at least one neighbor, since the normalized sum over $k\geq1$ independent neighbors has the same mean as a single contribution. The homogeneous reduction therefore yields an effective coupling that interpolates between the additive dilute limit and a saturated high-density limit, while the full equation permits spatial inhomogeneity. The closure is expected to perform better when rotational noise and short interaction durations limit the buildup of interparticle correlations, whereas prolonged encounters can reduce its accuracy even at low density~\cite{Boltz2024_entropy}. {The relevant dimensionless parameters are discussed in Sec.~\ref{subsec:simulation_setup}.}  Correlations of this kind are generic in persistent active systems, which develop velocity correlations even without explicit alignment~\cite{Marconi2021}. We test the predicted transient dynamics of the angular Fourier modes against particle simulations across mean neighbor numbers, noise strengths, and couplings, using different initial angular distributions and both alignment and anti-alignment. For a nematic initial condition, the mean-field interaction term vanishes identically, so that any interaction effect in the simulations directly measures correlations.
 
For positive coupling, we derive the threshold for the instability of the homogeneous isotropic state and compare its density dependence with agent-based simulations. Our prediction recovers the high-density mean-field limit $D_r^c/\Gamma=1/2$ derived by \citeauthor{Chepizhko2021}~\cite{Chepizhko2021} and extends it by explicitly accounting for the finite number of neighbors, connecting the dilute regime to the saturated high-density threshold. The critical-noise estimates from agent-based simulations agree well with the mean-field prediction at low and high mean neighbor numbers, with modest deviations at intermediate values. Together with the transient-mode discrepancies at low rotational noise, these deviations motivate a future Landau-like extension~\cite{Patelli2021,Boltz2024_entropy} incorporating pair correlations, which lies beyond the scope of the present mean-field study. At high density, the homogeneous dynamics of the normalized model becomes indistinguishable from that of an additive model with rescaled coupling, but its response to density perturbations does not. A linear stability analysis of the homogeneous polar state shows that, in reduced variables, the long-wavelength instability region of additive models is independent of density, whereas for normalized torques it shrinks with increasing density. The normalized model therefore cannot be mapped onto an additive one by a reparametrization of density and coupling, even at the mean-field level.
 
The remainder of the paper is organized as follows. We first introduce the microscopic model, together with two additive comparison models, and derive its mean-field kinetic equation. We then test the closure against the transient relaxation of angular Fourier modes in particle simulations for different initial angular distributions. Finally, we turn to the onset of polar order and the longitudinal stability of the homogeneous ordered state, where the normalization changes the density dependence qualitatively, before concluding with the scope and limitations of the theory.

\section{Models}

We consider $N$ self-propelled particles moving in a two-dimensional square domain of side length $L$ with periodic boundary conditions. The microscopic state of particle $i$ is specified by its position $\bm r_i$ and orientation angle $\theta_i$. We denote its phase-space coordinate by $\bm x_i=(\bm r_i,\theta_i)$, with $d\bm x_i=d\bm r_i\,d\theta_i$, and its orientation by $\bm e_i=(\cos\theta_i,\sin\theta_i)$.

The particles move at constant speed $v_0$,
\begin{equation}
\dot{\bm r}_i=v_0\bm e_i,
\label{eq:micro_r}
\end{equation}
while their orientations evolve through alignment and rotational diffusion,
\begin{equation}
\dot{\theta}_i =
\frac{\Gamma}{n_i}
\sum_{j\ne i}a_{ij}\sin(\theta_j-\theta_i)
+\sqrt{2D_r}\,\zeta_i(t).
\label{eq:micro_theta}
\end{equation}
Here, $\Gamma$ is the coupling strength, $D_r$ is the rotational diffusion coefficient, and $\zeta_i(t)$ is Gaussian white noise satisfying
$\langle\zeta_i(t)\rangle=0$ and
$\langle\zeta_i(t)\zeta_j(t')\rangle
=\delta_{ij}\delta(t-t')$.

The metric interaction indicator is $a_{ij}=\Theta(R-|\bm r_j-\bm r_i|)$, where the distance is evaluated with periodic boundary conditions (PBCs) in both directions and $R$ is the interaction radius. The instantaneous neighbor number is $n_i=\sum_{j\ne i}a_{ij}$, excluding the focal particle. We explicitly note that this differs from some models in the literature, such as to our understanding the one in ref.~\citenum{Chepizhko2021}. We will address this where it is relevant. Our rationale for not including the focal particle is that we want $\Gamma$ to be the coupling in the dilute limit of pair interactions. In our definition this corresponds to $n_i=1$ and the pair interaction is indeed $\Gamma$ and not $\Gamma/2$.

The alignment torque is then
\begin{equation}
A_i(\bm x_1,\ldots,\bm x_N)
=
\begin{cases}
\displaystyle
\frac{\Gamma}{n_i}
\sum_{j\ne i}a_{ij}\sin(\theta_j-\theta_i),
& n_i>0,\\[6pt]
0, & n_i=0.
\end{cases}
\label{eq:Ai}
\end{equation}

Normalization by the instantaneous neighbor number is
the central feature of the model. It introduces a density-dependence to the interaction, this is a generic feature of effective coarse-grained interactions that can pose a significant challenge for theory~\cite{louis2002}. The contribution of
each interacting pair depends on the neighbor number of the
interaction region and therefore cannot be represented
by independent pair torques with a fixed coupling.

In the course of the manuscript, we will assess the relevance of the non-additivity by comparing the results from this model (model I) to those from two {\em additive} variants. These correspond to the intuitive limits in the dilute and dense regime. In the dense regime, we expect negligible number fluctuations and $n_i \approx M = \langle n_i \rangle$. Thus, it is natural to consider comparison with an additive model (model II) found by replacing $\Gamma/n_i \to \Gamma/M$. In the dilute regime, we expect only pair collisions to be relevant, which correspond to $n_i=1$. We will thus consider an additive model with $\Gamma/n_i \to \Gamma$ (Model III).

\section{Mean-Field Kinetic Theory}

\subsection{Exact one-particle equation and neighbor number decomposition}

We begin with the normalized $N$-particle probability
density $\mathcal{P}_N(\bm x_1,\ldots,\bm x_N,t)$. The corresponding Fokker--Planck equation is
\begin{equation}
\begin{split}
\partial_t \mathcal{P}_N
={}&
-\sum_{i=1}^{N}
\bm\nabla_i\cdot(v_0\bm e_i \mathcal{P}_N)
-\sum_{i=1}^{N}
\partial_{\theta_i}(A_i \mathcal{P}_N)
+D_r\sum_{i=1}^{N}\partial_{\theta_i}^2 \mathcal{P}_N.
\end{split}
\label{eq:PN_FP}
\end{equation}
Here, $\bm\nabla_i\equiv\partial/\partial{\bm r}_i$ denotes
the spatial gradient with respect to the position of
particle $i$. 

We define the one-particle function by integrating the $N$-particle function $\mathcal{P}_N$
over the degrees of freedom of all particles except a
focal particle, labeled $1$ without loss of generality,
\begin{equation}
p_1(\bm x_1,t)
=
N\int \mathcal{P}_N(\bm x_1,\ldots,\bm x_N,t)
\,d\bm x_2\cdots d\bm x_N.
\label{eq:p1_def}
\end{equation}
It satisfies the normalization
$\int p_1(\bm x_1,t)\,d\bm x_1=N$ to account for the choice in the selection of the pivot particle. Throughout this work, we stress different normalizations by using different symbols. The specific choice of normalization is motivated by the most accessible presentation.
Similarly, integrating Eq.~\eqref{eq:PN_FP} over the degrees of freedom
of all particles except the focal particle $1$ yields
\begin{equation}
\partial_t p_1(\bm x_1,t)
=
-v_0\bm e_1\cdot\bm\nabla_1p_1(\bm x_1,t)
-\partial_{\theta_1}\mathcal I
+D_r\partial_{\theta_1}^2p_1(\bm x_1,t),
\label{eq:p1_exact}
\end{equation}
where we have written the collision integral as $\mathcal{I}_{\text{coll}}=-\partial_{\theta_1} \mathcal I$ using
\begin{equation}
\mathcal I
=
N\int A_1 \mathcal{P}_N(\bm x_1,\ldots,\bm x_N,t)
\,d\bm x_2\cdots d\bm x_N
\label{eq:I_exact}
\end{equation}
 to simplify the notation later.
 
It is instructive to consider the effect of the non-additive factor $1/n_1$ in $A_1$. For pairwise additive torques, the integral in Eq.~\eqref{eq:I_exact} reduces to an integral over the two-particle distribution, whose evolution in turn involves the three-particle distribution, and so on, which establishes the BBGKY hierarchy. With the factor $1/n_1$, the contribution of each configuration depends on the number of particles inside the interaction region, and the integral cannot be reduced to a fixed number of reduced distributions. We therefore partition configuration space according to the number of neighbors of the focal particle before introducing a statistical closure. In the language of the theory of point processes~\cite{daley,chiu}, the resulting contributions are expressed through Janossy densities, i.e. probability densities for finding exactly $k$ particles in a given region at specified positions, here for the configuration seen from the focal particle, which is described by its Palm distribution~\cite{daley}. Unlike the reduced distribution functions of the BBGKY hierarchy, which make no statement about the remaining particles, these densities are exclusive, and each of them involves distribution functions of all orders. Our presentation here is very close to the treatment of the Vicsek model by \citeauthor{Ihle2011}~\cite{Ihle2011}.

For a fixed focal particle, let
$\Omega_1=\{\bm r:|\bm r-\bm r_1|\le R\}$ denote
its interaction disk, and let $\Omega_1^c$ denote
the complement within the periodic domain.
For every other particle, the phase-space integration
can be separated as
\begin{equation}
    \int d\bm x_j
=
\int_{\Omega_1}d\bm x_j
+
\int_{\Omega_1^c}d\bm x_j.
\label{eq:x_sum}
\end{equation}
The spatial domain is restricted in these integrals,
while the orientation is integrated over a full period.

Expanding the product $\prod_{j=2}^{N} \int d{\bm x}_j$ in Eq. (\ref{eq:I_exact}) of $N-1$ such sums, as described in Eq. (\ref{eq:x_sum}) produces $2^{N-1}$ assignments of particles to the inside and
outside regions. Because the particles are identical
and their joint distribution is symmetric w.r.t to particle permutations,
assignments with the same neighbor number give identical
integrated contributions. They can therefore be
grouped according to the neighbor number $k$ of particles
inside $\Omega_1$.

We denote the contribution from neighbor number $k$ by
$\mathcal I_k$, where $0\le k\le N-1$.
There are $C_k=\binom{N-1}{k}=(N-1)!/[k!(N-1-k)!]$ equivalent choices of the particles inside the disk. We may choose particles $2,\ldots,k+1$ as
representatives and include all choices through $C_k$.
Thus,
\begin{equation}
\mathcal I=\sum_{k=0}^{N-1}\mathcal I_k.
\label{eq:I_occupancy_sum}
\end{equation}
This regrouping preserves the complete configuration
space, since $\sum_{k=0}^{N-1}C_k=2^{N-1}$.

Within each nonempty neighbor number class, $n_1=k$, so the
fluctuating normalization becomes the fixed factor
$1/k$. For $k\ge1$,
\begin{equation}
\begin{split}
\mathcal I_k
={}&
NC_k
\int_{\Omega_1}d\bm x_2\cdots d\bm x_{k+1}
\int_{\Omega_1^c}d\bm x_{k+2}\cdots d\bm x_N
\frac{\Gamma}{k}
\sum_{j=2}^{k+1}
a_{1j}\sin(\theta_j-\theta_1)
P_N(\bm x_1,\ldots,\bm x_N,t).
\end{split}
\label{eq:Ik_exact}
\end{equation}
The empty-neighborhood contribution is
$\mathcal I_0=0$. This decomposition treats the
instantaneous denominator explicitly and remains
exact before any closure is imposed.

\subsection{Molecular-chaos approximation}

We now neglect two-particle and higher-order
correlations by adopting the molecular-chaos
approximation,
\begin{equation}
\mathcal{P}_N(\bm x_1,\ldots,\bm x_N,t)
\approx  \frac{1}{N^N} \prod_{i=1}^{N} p_1(\bm x_i,t) \label{eq:MC} \text{.}
\end{equation}
Here, the one-particle function is divided by $N$ so that the contribution from each particle is normalized to one. We introduce the local neighbor number functional
\begin{equation}
M_1[p_1](\bm x_1,t)
=
\int_{\Omega_1}d\bm x_2\,p_1(\bm x_2,t),
\label{eq:MR}
\end{equation}
and the angular alignment functional
\begin{equation}
S_1[p_1](\bm x_1,t)
=
\int_{\Omega_1}d\bm x_2\,
p_1(\bm x_2,t)\sin(\theta_2-\theta_1).
\label{eq:SR}
\end{equation}
The quantity $M_1$ depends on the focal position but
not its orientation, whereas $S_1$ generally depends
on both. Under the factorized distribution, the mean
number of other particles inside the disk is
$(N-1)M_1/N$, which approaches $M_1$ as $N\to\infty$.
In spatially homogeneous states, both functionals
become independent of the focal position.

Using the factorization of Eq.~\eqref{eq:MC} in
Eq.~\eqref{eq:Ik_exact} gives
\begin{align}
\begin{split}
\mathcal I_k
={}&
\Gamma C_kp_1(\bm x_1,t)
\left\{
\int_{\Omega_1}d\bm x_2\cdots d\bm x_{k+1}
\left[
\frac{1}{k}\sum_{j=2}^{k+1}
a_{1j}\sin(\theta_j-\theta_1)
\right]
\prod_{j=2}^{k+1}\frac{p_1(\bm x_j,t)}{N}
\right\}
\\
&\times
\left\{
\int_{\Omega_1^c}d\bm x_{k+2}\cdots d\bm x_N
\prod_{j=k+2}^{N}\frac{p_1(\bm x_j,t)}{N}
\right\}\end{split}
\\
\begin{split}
={}&
\Gamma C_kp_1(\bm x_1,t)
\left\{
\frac{M_1^{k-1}}{N^k}
\int_{\Omega_1}d\bm x_2\,
p_1(\bm x_2,t)\sin(\theta_2-\theta_1)
\right\}
\left\{
\left[
\int_{\Omega_1^c}d\bm x_l\,
\frac{p_1(\bm x_l,t)}{N}
\right]^{N-1-k}
\right\}.
\end{split}
\label{eq:expand}
\end{align}

Here we used that all $k$ particles inside the disk are statistically
equivalent and thus there are $k$ statistically identical interaction terms with a pre-factor of $1/k$, eliminating the sum. One integration gives, $\int_{\Omega_1}d\bm x_2\,
\frac{p_1(\bm x_2,t)}{N}\sin(\theta_2-\theta_1)=S_1/N$, and the
remaining $k-1$ integrations each lead to a constant factor of $M_1/N$.
Each outside integration contributes, $\int_{\Omega_1^c}d\bm x_l\,
\frac{p_1(\bm x_l,t)}{N}=\int d\bm x_l\,
\frac{p_1(\bm x_l,t)}{N}-\int_{\Omega_1}d\bm x_l\,
\frac{p_1(\bm x_l,t)}{N}=1-M_1/N$. Consequently,
\begin{equation}
\mathcal I_k
=
\Gamma C_kp_1(\bm x_1,t)
\frac{S_1}{N}
\left(\frac{M_1}{N}\right)^{k-1}
\left(1-\frac{M_1}{N}\right)^{N-1-k}.
\label{eq:Ik_MF}
\end{equation}
Summing over nonempty neighbor number classes gives
\begin{equation}
\mathcal I
=
\Gamma p_1(\bm x_1,t)\frac{S_1}{M_1}
\sum_{k=1}^{N-1}
\binom{N-1}{k}
\left(\frac{M_1}{N}\right)^k
\left(1-\frac{M_1}{N}\right)^{N-1-k}.
\label{eq:I_binomial}
\end{equation}
Performing the binomial sum, one obtains
\begin{equation}
\mathcal I
=
\Gamma p_1(\bm x_1,t)\frac{S_1}{M_1}
\left[
1-\left(1-\frac{M_1}{N}\right)^{N-1}
\right].
\label{eq:I_MF_finiteN}
\end{equation}

In the thermodynamic limit at fixed local neighbor number,
$(1-M_1/N)^{N-1}\to e^{-M_1}$, yielding
\begin{equation}
\mathcal I
=
\Gamma p_1(\bm x_1,t)\frac{S_1}{M_1}
(1-e^{-M_1}).
\label{eq:I_MF_largeN}
\end{equation}
Thus, the fluctuating normalization produces a neighbor-number-dependent prefactor, the probability $1-e^{-M_1}$ of finding at least one neighbor. The binomial weights in Eq.~\eqref{eq:I_binomial} are the neighbor-number statistics of independently placed particles and become Poisson weights with mean $M_1$ for $N\to\infty$. That the presence and state of the focal particle do not alter these statistics is a property of independent configurations, formalized by the Slivnyak--Mecke theorem~\cite{chiu}, and is precisely what molecular chaos assumes. Pair correlations would make the neighbor statistics depend on the state of the focal particle. The result also shows what the closure can and cannot capture. Given $n_1=k\geq1$, the normalized torque is the average of $k$ independent, identically distributed contributions and therefore has the same mean as a single one, so that the normalization enters only through the probability of an empty neighborhood. The dependence of the torque fluctuations on $k$, the other consequence of the normalization, is absent at this level and enters only through correlations.

Substitution into Eq.~\eqref{eq:p1_exact} yields
the closed kinetic equation
\begin{equation}
\begin{split}
\partial_t p_1(\bm x_1,t)
+v_0\bm e_1\cdot\bm\nabla_1p_1(\bm x_1,t)
={}&
-\partial_{\theta_1}
\left[
A_{\mathrm{MF}}[p_1](\bm x_1,t)p_1(\bm x_1,t)
\right] +D_r\partial_{\theta_1}^2p_1(\bm x_1,t),
\end{split}
\label{eq:FP_final}
\end{equation}
with mean-field angular drift
\begin{equation}
A_{\mathrm{MF}}[p_1](\bm x_1,t)
=
\Gamma
\frac{1-e^{-M_1[p_1](\bm x_1,t)}}{M_1[p_1](\bm x_1,t)}
\int_{\Omega_1}d\bm x_2\,
p_1(\bm x_2,t)\sin(\theta_2-\theta_1).
\label{eq:AMF_final}
\end{equation}

Equations~\eqref{eq:FP_final} and
\eqref{eq:AMF_final} constitute the central
mean-field description. They retain the effect of
instantaneous neighbor normalization within the
molecular-chaos approximation. We stress here the unusual dependence on the density~\cite{louis2002} as the effective coupling strength is manifest density-dependent.

For the sake of completeness and easier comparison to the literature~\cite{Chepizhko2021}, we briefly consider the variant of our model in which the focal particle is itself counted in the normalization. This amounts to setting $n_i\to n_i+1$ in the calculation. And the result of this calculation is~\cite{Ihle2023,kursten2021}
\begin{equation}
A^{\text{incl}}_{\mathrm{MF}}[p_1](\bm x_1,t)
=
\Gamma
\frac{M_1[p_1]-1+e^{-M_1[p_1](\bm x_1,t)}}{M_1[p_1](\bm x_1,t)^2}
\int_{\Omega_1}d\bm x_2\,
p_1(\bm x_2,t)\sin(\theta_2-\theta_1).
\label{eq:AMF_finalincl}
\end{equation}
In line with the prior discussion, we find that there is an effective factor of $1/2$ in the dilute limit from including the focal particle. In the dense limit, the two conventions agree with each other. We note that the same result (the pre-factor, by way of Poissonian point statistics) is also found in MPCD calculations~\cite{Ihle2005}.

\subsection{Homogeneous kinetic equation}

To compare the theory with angular-mode measurements,
we consider spatially homogeneous states,
$p_1(\bm r,\theta,t)=\rho_0f(\theta,t)$, where
$\int_0^{2\pi}f(\theta,t)\,d\theta=1$.
The neighbor number functional becomes
$M_1=M=\rho_0\pi R^2$, and the angular drift reduces to
\begin{equation}
A_{\mathrm{MF}}(\theta,t)
=
\Gamma(1-e^{-M})
\int_0^{2\pi}d\theta'\,
f(\theta',t)\sin(\theta'-\theta).
\label{eq:AMF_hom}
\end{equation}
The homogeneous kinetic equation is therefore
\begin{equation}
\begin{split}
\partial_tf(\theta,t)
={}&
-\partial_\theta
\left[
\Gamma(1-e^{-M})f(\theta,t)
\int_0^{2\pi}d\theta'\,
f(\theta',t)\sin(\theta'-\theta)
\right]
+D_r\partial_\theta^2f(\theta,t).
\end{split}
\label{eq:FP_hom}
\end{equation}

For comparison, additive pairwise alignment with fixed microscopic coupling $\Gamma$ gives (see model III in Eq. \eqref{eq:comparison_models} below) \cite{Peruani2008}
\begin{equation}
\begin{split}
\partial_tf(\theta,t)
={}&
-\partial_\theta
\left[
\Gamma M f(\theta,t)
\int_0^{2\pi}d\theta'\,
f(\theta',t)\sin(\theta'-\theta)
\right]
+D_r\partial_\theta^2f(\theta,t).
\end{split}
\label{eq:FP_hom_additive}
\end{equation}
The normalized model instead has effective mean-field coupling
\begin{equation}
\Gamma_{\mathrm{eff}}(M)=\Gamma(1-e^{-M}).
\label{eq:Gamma_eff}
\end{equation}
For $M\ll1$, the effective mean-field coupling reduces to $\Gamma M$,
recovering the additive-model result, whereas for $M\gg1$, it saturates at the bare coupling $\Gamma$.

\subsection{Fourier representation}

We expand the normalized angular distribution as
\begin{equation}
f(\theta,t)
=
\sum_{m=-\infty}^{\infty}\hat f_m(t)e^{im\theta},
\qquad
\hat f_m(t)
=
\frac{1}{2\pi}\int_0^{2\pi}
f(\theta,t)e^{-im\theta}\,d\theta.
\label{eq:Fourier_expansion}
\end{equation}
Normalization gives $\hat f_0=1/(2\pi)$, while the
real-valued angular distribution implies
$\hat f_{-m}=\hat f_m^\ast$.
For reflection-symmetric initial distributions,
the homogeneous dynamics preserves real coefficients,
so $\hat f_{-m}=\hat f_m$.

The angular convolution in Eq.~\eqref{eq:FP_hom}
depends only on the first Fourier modes.
Substitution of Eq.~\eqref{eq:Fourier_expansion}
gives the coupled mode equations
\begin{equation}
\dot{\hat f}_m
=
-D_rm^2\hat f_m
+\pi\Gamma_{\mathrm{eff}}(M)m
\left(
\hat f_1\hat f_{m-1}-\hat f_{-1}\hat f_{m+1}
\right).
\label{eq:mode_general}
\end{equation}
For reflection-symmetric states, these simplify to
\begin{equation}
\dot{\hat f}_m
=
-D_rm^2\hat f_m
+\pi\Gamma_{\mathrm{eff}}(M)m\hat f_1
\left(\hat f_{m-1}-\hat f_{m+1}\right).
\label{eq:mode_real}
\end{equation}
The first three modes illustrate the nonlinear
coupling between successive harmonics,
\begin{align}
\dot{\hat f}_1
&=
-D_r\hat f_1
+\pi\Gamma_{\mathrm{eff}}(M)\hat f_1
(\hat f_0-\hat f_2),
\label{eq:P1}
\\
\dot{\hat f}_2
&=
-4D_r\hat f_2
+2\pi\Gamma_{\mathrm{eff}}(M)\hat f_1
(\hat f_1-\hat f_3),
\label{eq:P2}
\\
\dot{\hat f}_3
&=
-9D_r\hat f_3
+3\pi\Gamma_{\mathrm{eff}}(M)\hat f_1
(\hat f_2-\hat f_4).
\label{eq:P3}
\end{align}
We next test these coupled mode equations against particle
simulations with different initial harmonic contents in the next section.

We do not derive hydrodynamic equations of Toner--Tu type. Their structure is fixed by symmetry and follows from the mode hierarchy by a standard closure; for the present model, such a closure would only modify the coefficients, while discarding the information we are primarily interested in. The low-order modes of the angular density $F=\rho f$ are the hydrodynamic fields themselves,
\begin{equation}
\rho=2\pi\hat F_0,\qquad
p_x+\mathrm{i}p_y=2\pi\hat F_{-1},\qquad
\mathsf Q_{xx}+\mathrm{i}\mathsf Q_{xy}=\pi\hat F_{-2},
\end{equation}
with $\bm p=\int F\,\bm e\,\mathrm d\theta$ the polarization density and $\mathsf Q=\int F\,(\bm e\otimes\bm e-\mathsf I/2)\,\mathrm d\theta$ the nematic tensor. Hydrodynamic equations follow by truncating the hierarchy at $m=2$, slaving $\hat F_{\pm2}$ to the polar mode, and expanding in gradients near the ordering threshold~\cite{bertin2009,Ihle2011,Peshkov2014,Ihle2016}. The normalization enters this procedure only through the alignment coefficient, i.e. through $\Gamma_{\mathrm{eff}}(M)$ and its density dependence. The resulting equations would therefore add approximations without adding information. Moreover, the transient relaxation considered below involves higher harmonics far from the near-threshold regime in which the slaving is justified, and it is precisely in these harmonics that mean field and simulations differ. The nematic initial condition, with a vanishing polar mode, lies outside a polar hydrodynamic description altogether and requires at least nemato-hydrodynamic equations (beyond the Toner-Tu type). For the stability of the ordered state (Sec.~\ref{sec:linear_stability}), we retain the modes $m=0,1,2$, the level of truncation underlying the hydrodynamic equations, but keep the full nonlocal interaction kernel instead of a gradient expansion, since it controls the dispersion at finite wavenumbers and hence the onset of instability $k^*$ (see below).

\section{Agent-based simulations and transient relaxation}\label{sec:results}

In the following two sections, we present our results~\footnote{The data generated and analysed during this study are publicly available at the Zenodo repository: \url{https://doi.org/10.5281/zenodo.23812956}.}  from agent-based simulations and analytical linear stability theory. For a clearer separation, we have split this into one section that considers the transient relaxation and one that specifically considers the flocking transition under aligning coupling. The numerical setup is the same. Some additional figures are presented in Appendix~\ref{app:additional}.

\subsection{Numerical setup and comparison models}
\label{subsec:simulation_setup}

All particle simulations use units of length $R$ (interaction radius) and time
$R/v_0$, effectively corresponding to $R=1$ and $v_0=1$. {Three dimensionless parameters (the coupling $g$, the P\'eclet number $\mathrm{Pe}$ and the neighbor number $M$) control the dynamics and also the quality of the discussed closure. Encounters between particles last a time of order $R/v_0$ and the scale of rotations due to an encounter is thus $\lvert g\rvert$ with $g=\Gamma R /v_0$. Comparing the free persistence length of the random walk due to orientational noise with the interaction radius, we identify the P\'eclet number $\mathrm{Pe}=v_0/(D_r R)$ as the effective strength of the noise. While our results depend on the interaction between these two (i.e. the product $g \mathrm{Pe}$), they individually affect the accuracy of the mean-field closure. Molecular chaos is the leading order of an expansion in $g$ and correlations enter at order $g^2$~\cite{Boltz2024_entropy}. For anti-aligning coupling, encounters are short, and the noise accumulated during a single encounter, of order $1/\mathrm{Pe}$, is negligible. For aligning coupling, aligned pairs move together and an encounter lasts until, e.g., noise separates them, so that large $\mathrm{Pe}$ implies prolonged encounters and stronger correlations. The role of noise during encounters, negligible in the first case and essential in the second, is analyzed in Ref.~\cite{Boltz2026} which also establishes the validity of using deterministic kinetic theory at finite inverse P\'eclet numbers. For $\lvert g\rvert$ of order one, particles are turned relevantly within a single encounter. This cannot be covered within mean-field and a full analysis fo the scattering problem is warranted, which can be solved in the dilute limit~\cite{Ihle2023}. } The equations of motion are integrated using the Euler--Maruyama method in a periodic square domain of size $L$, with time step $\Delta t=10^{-3}$. We vary the mean neighbor number $M=\rho_0\pi R^2$, with $\rho_0=N/L^2$, by adjusting the system size $L=R\sqrt{N\pi/M}$ while keeping the number of particles, $N=1000$, fixed.
Transient-mode results are averaged over $500$ independent realizations.
We use an anti-aligning $\Gamma=-0.1$ for the mode relaxation, vary $\Gamma$ in Fig.~\ref{fig5}, and set $\Gamma=0.1$ for the
critical-noise calculations in Fig.~\ref{fig6}.
The latter use $100$ independent realizations, see Appendix~\ref{app:a} for details. We compare the agent-based model (ABM) results with numerical solutions of the coupled mean-field mode equations, see Eq.~\eqref{eq:mode_general}.
The coupled mode equations were integrated using the adaptive
\textit{solve\_ivp} routine from the Python \textit{SciPy}
library~\cite{Virtanen2020}. We used a Fourier-mode cutoff of $m_{\max}=10$ for all initial conditions, unless stated otherwise.

To isolate the effect of the non-additivity from the instantaneous neighbor normalization,
we compare three models with identical position dynamics, as described by Eq.~\eqref{eq:micro_r}.
Model I is the normalized model defined in
Eq.~\eqref{eq:micro_theta}, whereas Models II and III use
fixed additive pairwise alignment couplings $\Gamma/M$ and $\Gamma$, respectively.
Their angular dynamics can be written as $\dot{\theta}_i
=
c_i\sum_{j\ne i}a_{ij}\sin(\theta_j-\theta_i)
+\sqrt{2D_r}\,\zeta_i(t)$ with
\begin{equation}
c_i
=
\begin{cases}
\Gamma/n_i \; (0 \text{ if } n_i=0), & \text{Model I},\\[2pt]
\Gamma/M, & \text{Model II},\\[2pt]
\Gamma,   & \text{Model III}.
\end{cases}
\label{eq:comparison_models}
\end{equation}
The global neighbor number parameter $M$ remains fixed during each
run, while the local neighbor number $n_i$ fluctuates as
particles move into and out of the interaction region.

Their homogeneous mode hierarchies have the form
of Eq.~\eqref{eq:mode_real}, with
$\Gamma_{\mathrm{eff}}(M)$ given by
\begin{equation}
\Gamma_{\mathrm{eff}}(M)=
\begin{cases}
\Gamma(1-e^{-M}), & \text{Model I},\\
\Gamma,         & \text{Model II},\\
\Gamma M,       & \text{Model III}.
\end{cases}
\label{eq:comparison_couplings}
\end{equation}
Here, we distinguish the microscopic alignment coupling $c_i$ from
the effective mean-field coupling $\Gamma_{\mathrm{eff}}$.
Thus, Model I approaches Model III in the dilute
limit and Model II at high neighbor number (for homogeneous systems), while all
three couplings differ at intermediate $M$.

The initial angular distributions are chosen to be reflection
symmetric, giving $\hat f_{-m}=\hat f_m$ and hence we have purely real Fourier
coefficients (see Table~\ref{tab:initial_distributions}).
The real parts of the modes measured in the ABM simulations are
\begin{equation}
\hat f_m(t)
=
\frac{1}{2\pi N}
\left\langle
\sum_{i=1}^{N}\cos[m\theta_i(t)]
\right\rangle_{\mathrm{ens}},
\label{eq:simulation_modes}
\end{equation}
where $\langle \cdot \rangle_{\mathrm{ens}}$ denotes an ensemble
average. Reflection symmetry is preserved in the ensemble
distribution, so the imaginary parts vanish in expectation,
although finite sampling may produce small residuals.

\subsection{Initial angular distributions}

We use three initial angular distributions to probe
nonlinear mode coupling and the limitations of the
mean-field approximation.
The normalized periodic top-hat function is
\begin{equation}
H_w(\theta)=
\begin{cases}
\dfrac{1}{w}, & |\theta|_{2\pi}<\dfrac{w}{2},\\[4pt]
0, & \text{otherwise},
\end{cases}
\label{eq:periodic_top_hat}
\end{equation}
where $0<w<2\pi$ is its full width and
$|\theta|_{2\pi}=\min_{\ell\in\mathbb Z}
|\theta+2\pi\ell|$ is the shortest angular distance
from zero. Here, $\mathbb{Z}$ denotes the set of all integers.
The normalized wrapped Gaussian is defined as
\begin{equation}
G_\sigma(\theta)
=
\frac{1}{\sqrt{2\pi}\sigma}
\sum_{\ell\in\mathbb Z}
\exp\left[-\frac{(\theta+2\pi\ell)^2}{2\sigma^2}\right],
\label{eq:wrapped_gaussian}
\end{equation}
where $\sigma$ is the standard deviation of the
underlying Gaussian. Both functions are periodic and integrate to
unity over one period.

Table~\ref{tab:initial_distributions} summarizes the initial
angular distributions and their Fourier coefficients under
the convention in Eq.~\eqref{eq:Fourier_expansion}, with
$\operatorname{sinc}(x)=\sin(x)/x$ and
$\operatorname{sinc}(0)=1$.
The parameters and symmetry properties are specified in
the table caption.
Figure~\ref{fig0} in Appendix~\ref{app:additional} illustrates these distributions, their
harmonic contributions $2\hat{f}_m(0)\cos(m\theta)$, and
the corresponding initial coefficients.
The nematic distribution has vanishing odd modes, while
the chosen widths and Gaussian peak separation also give
$\hat{f}_6(0)=0$ for the nematic case and
$\hat{f}_2(0)=0$ for the bimodal wrapped Gaussian shown.
These initially vanishing modes provide useful tests of
mode generation during the subsequent dynamics. These initial distributions specify only the particle orientations. Initial positions are sampled independently
and uniformly within the periodic simulation box, giving
a spatially homogeneous ensemble with density
$\rho_0=M/(\pi R^2)$.

\begin{table}[tb]
\small
\begin{tabularx}{.62\textwidth}{ccc}
\toprule
\textbf{Initial distribution}
& \textbf{$f(\theta,0)$}
& \textbf{$\hat f_m(0)$}\\
\midrule
Top hat
& $\displaystyle H_\alpha(\theta)$
& $\displaystyle
\frac{1}{2\pi}
\operatorname{sinc}\left(\frac{m\alpha}{2}\right)$
\\[10pt]
Nematic two top hats
& $\displaystyle
\frac{H_\beta(\theta)+H_\beta(\theta-\pi)}{2}$
& $\displaystyle
\frac{1+(-1)^m}{4\pi}
\operatorname{sinc}\left(\frac{m\beta}{2}\right)$
\\[10pt]
Bimodal wrapped Gaussian
& $\displaystyle
\frac{G_\sigma(\theta-\theta_0)+G_\sigma(\theta+\theta_0)}{2}$
& $\displaystyle
\frac{e^{-m^2\sigma^2/2}}{2\pi}\cos(m\theta_0)$
\\[4pt]
\bottomrule
\end{tabularx}
\caption{
Initial angular distributions and their Fourier
coefficients. All distributions are normalized,
with $\hat f_0(0)=1/(2\pi)$, and have real coefficients.
The single top hat has full width $\alpha=5\pi/6$.
The nematic distribution consists of equally
weighted hats centered at $0$ and $\pi$, each
with full width $\beta=\pi/3$; all odd modes
vanish. For the bimodal wrapped Gaussian,
$\sigma=0.3$ and $\theta_0=\pi/4$ or $\pi/6$,
giving $\hat f_2(0)=0$ or $\hat f_3(0)=0$, respectively.
\label{tab:initial_distributions}}
\end{table}

\subsection{Model comparison and top-hat initial conditions}

\begin{figure}[tbh]
\includegraphics[width=\linewidth]{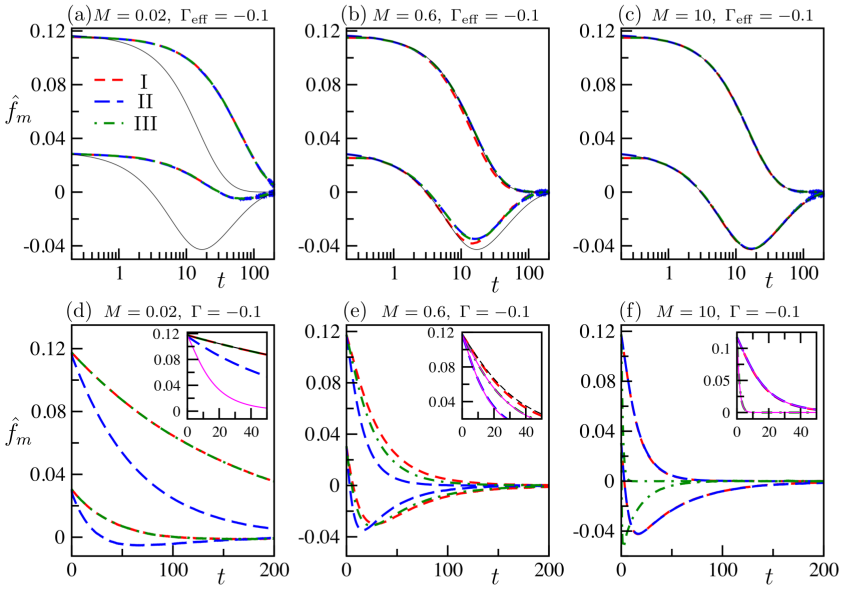}
\caption{
{Evolution of the first two non-conserved Fourier modes $\hat f_1$ (set of curves starting at higher value) and $\hat f_2$ (lower set of curves) from the single
top-hat initial distribution for Model I
(red dashed lines), Model II (blue dashed lines),
and Model III (green dash-dotted lines). In the upper row, panels (a) to (c), we compare the models at fixed $\Gamma_\text{eff}=-0.1$ for $M=0.02,0.6,10$. Here, we use logarithmic scaling of the time axis to highlight the transient behavior. Since we compare spatially homogeneous state there is relatively little influence of the various interaction rules and the model agree mostly with the strongest deviations at intermediate neighbor numbers as expected. For small $M$ (Panel (a)), the value of $\Gamma$ needed for $\Gamma_{\text{eff}}$ is very large and there are drastic deviations from the mean-field prediction in Model~I (thin gray line in panels (a) to (c)). At large $M$ and small $\Gamma$ on the contrary, mean-field theory is indistinguishable from the numerical data (Panel (c)). In the lower row, panels (d) to (f), we present the values of $M$ at fixed $\Gamma=-0.1$ for comparison. This means that the value of $\Gamma_\text{eff}$ is model-dependent and shows the difference between the models.
Models I and III behave similarly at low $M$,
while Models I and II nearly coincide at high $M$.
At intermediate $M$, all three models differ. The insets in (d)--(f) compare the simulated
$\hat f_1$ with mean-field predictions: black solid
lines for Model I and magenta solid lines for
the additive models. For (a)--(f) we set $D_r=0.005$.
The model definitions and other common simulation
parameters are given in
Section~\ref{subsec:simulation_setup}, and
the initial distribution is specified in
Table~\ref{tab:initial_distributions}.}
\label{fig1}}
\end{figure}

Figure~\ref{fig1} compares the first two modes
of the three models, starting from the single
top-hat distribution.  {Panels (a) to (c) compare the the three models at a constant value of $\Gamma_\text{eff}=-0.1$, cp. eq.~\eqref{eq:comparison_couplings}, for different neighbor-numbers $M$. In accordance with physical intuition and in-line with mean-field being the first term in a asymptotic expansion in the coupling, strength, we find that the (model I) mean-field prediction works best at large values $M$ which corresponds to small $\Gamma$. We see that the mapping of the three models by way of $\Gamma_{\text{eff}}$ works rather well with small deviations at intermediary neighbor numbers. This is partially due to the fact that these relaxation measurements are done in spatially homogeneous states. As we will show below, the non-additivity is far more relevant when spatial variations corresponding to large Non-Poissonian fluctuations of the neighbor-number are taken into account. }
In panels (d) to (e), we compare the dynamics of the models at the same microscopic parameters, that is at fixed $\Gamma=-0.1$ with varying $M$. At low neighbor number, $M=0.02$, Models I and III
show similar dynamics, consistent with their
common dilute-limit coupling.
Model II relaxes substantially faster:
its effective alignment coupling is $\Gamma/M=-5$,
compared with $\Gamma=-0.1$ for Model III.
The inset of Fig.~\ref{fig1}(d) shows good
agreement with mean field for Models I and III,
but a substantial discrepancy for Model II. This failure reflects the large rotation per encounter in Model II in this regime: with $|\Gamma|/M=5$ and an encounter time of order $R/v_0$, an isolated pair rotates by several radians during a single encounter, so that correlations build up within each encounter and molecular chaos breaks down.
At high neighbor number, $M=10$, Models I and II
nearly coincide, as expected from the saturation
of the normalized effective mean-field coupling.
Their mean-field predictions also agree well
with the simulation results in the inset of
Fig.~\ref{fig1}(f).
Model III exhibits faster initial relaxation
because its effective alignment coupling increases in
magnitude with $M$. At intermediate neighbor number, $M=0.6$, all three
models display distinct mode evolutions.
The inset of Fig.~\ref{fig1}(e) shows that the
normalized mean-field theory captures the
observed $\hat f_1$ dynamics more closely than the
additive-model predictions capture their
respective simulation results.
This regime therefore provides a useful test
of the neighbor number-dependent prefactor.

We next examine the normalized model over a
broader range of neighbor number and rotational noise.
Figure~\ref{fig2} in Appendix~\ref{app:additional} shows that agreement with
mean field is generally better at higher noise
and lower neighbor number. As $D_r$ decreases, discrepancies become
more apparent, particularly in the higher
harmonics. The first mode can remain relatively
close to its prediction even when $\hat f_2$,
$\hat f_3$, and $\hat f_4$ differ substantially.
Higher modes therefore provide a more sensitive
test than the polar mode alone. Here and in the following (incl. additional data in the appendix), we use $\Gamma=-0.1$.

For some modes, agreement improves again at
$M=10$ relative to intermediate neighbor number.
This is consistent with reduced relative
neighbor number fluctuations at large $M$ and the
approach to an approximately constant
normalization. The theory already accounts for neighbor number fluctuations
within the molecular-chaos approximation.
The remaining discrepancies therefore suggest effects
beyond this closure, including correlations between
interacting particles.

\subsection{Bimodal wrapped-Gaussian initial conditions}

To test whether these trends depend on the
initial angular profile, we consider the
bimodal wrapped-Gaussian distribution in
Table~\ref{tab:initial_distributions}.
For $\theta_0=\pi/4$, $\hat f_2(0)=0$, whereas
for $\theta_0=\pi/6$, $\hat f_3(0)=0$.
The subsequent evolution of these modes probes
the nonlinear coupling in
Eq.~\eqref{eq:mode_real}.

Figure~\ref{fig3} in Appendix~\ref{app:additional} shows good agreement at
low neighbor number and higher noise.
As in the top-hat case, discrepancies become
more pronounced at lower noise, particularly
in the second mode at intermediate neighbor number.
The persistence of these trends across
different initial distributions supports their
interpretation as limitations of the
mean-field closure rather than effects
specific to one initial profile.

\subsection{Nematic two-top-hat initial conditions}

\begin{figure}[bth]
\includegraphics[width=\linewidth]{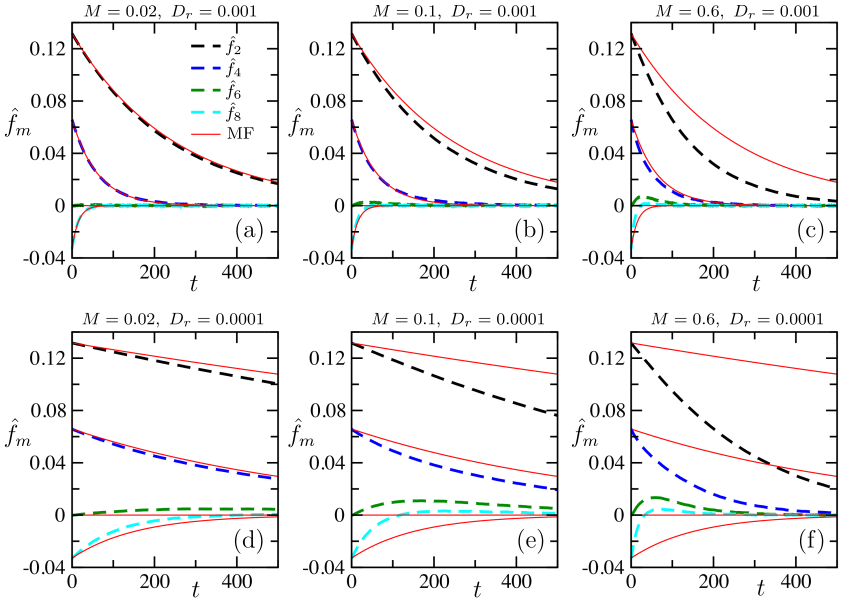}
\caption{
Evolution of $\hat f_2$, $\hat f_4$, $\hat f_6$, and $\hat f_8$
for Model I from the nematic two-top-hat
distribution in Table~\ref{tab:initial_distributions}.
Simulation results are dashed lines:
black for $\hat f_2$, blue for $\hat f_4$, green for $\hat f_6$,
and cyan for $\hat f_8$.
Mean-field predictions are red solid lines.
The columns represent $M=0.02$, $0.1$, and $0.6$.
Panels (a)--(c) correspond to $D_r=0.001$,
and panels (d)--(f) to $D_r=0.0001$.
Mean field predicts neighbor number-independent
diffusive relaxation according to
Eq.~\eqref{eq:nematic_diffusive_modes}.
The simulations instead exhibit
neighbor number-dependent relaxation and a nonzero
sixth mode, with larger deviations at higher
$M$ and lower noise. We again use $\Gamma=-0.1$ throughout.
Common simulation parameters are given in
Section~\ref{subsec:simulation_setup}.
\label{fig4}}
\end{figure}

The nematic initial distribution provides
a distinct test of the closure.
All odd modes vanish initially, and the chosen
hat width also gives $\hat f_6(0)=0$.
Within the homogeneous hierarchy,
$\hat f_1=0$ remains invariant because
Eq.~\eqref{eq:P1} is proportional to $\hat f_1$.
The alignment contribution therefore vanishes
for every mode, giving purely diffusive relaxation:
\begin{equation}
\hat f_m(t)=\hat f_m(0)e^{-D_rm^2t}.
\label{eq:nematic_diffusive_modes}
\end{equation}
This prediction is independent of $M$ and
$\Gamma$.

Figure~\ref{fig4} instead shows neighbor number-dependent
relaxation in the particle simulations.
Deviations increase at higher neighbor number and
lower noise.
Thus, a vanishing global polar mode does not
eliminate local interaction effects, although
it removes the alignment term from the
homogeneous mean-field hierarchy.
These results demonstrate dynamics beyond
molecular chaos and motivate a kinetic
description that retains correlations. {This is corroborated by further quantitative analysis of the scaling of the deviations in App.~\ref{app:corrections}.}
A Landau-like extension~\cite{Patelli2021,Boltz2024_entropy} is a possible route, but its quantitative predictions for this
model remain to be established. The nematic test is particularly clean in this respect. For any distribution with $\hat f_{\pm1}=0$, the mean torque exerted by an independent neighbor vanishes for every neighbor number, so the mean-field interaction term is identically zero. Any interaction effect observed in the simulations must therefore arise from correlations built up during encounters, which in a weak-coupling expansion enter at second order in $\Gamma$~\cite{Boltz2024_entropy}. Their growth with $M$ and with decreasing $D_r$ is consistent with more frequent and more persistent encounters.

\subsection{Dependence on alignment strength}

\begin{figure}[tbh]
\includegraphics[width=\linewidth]{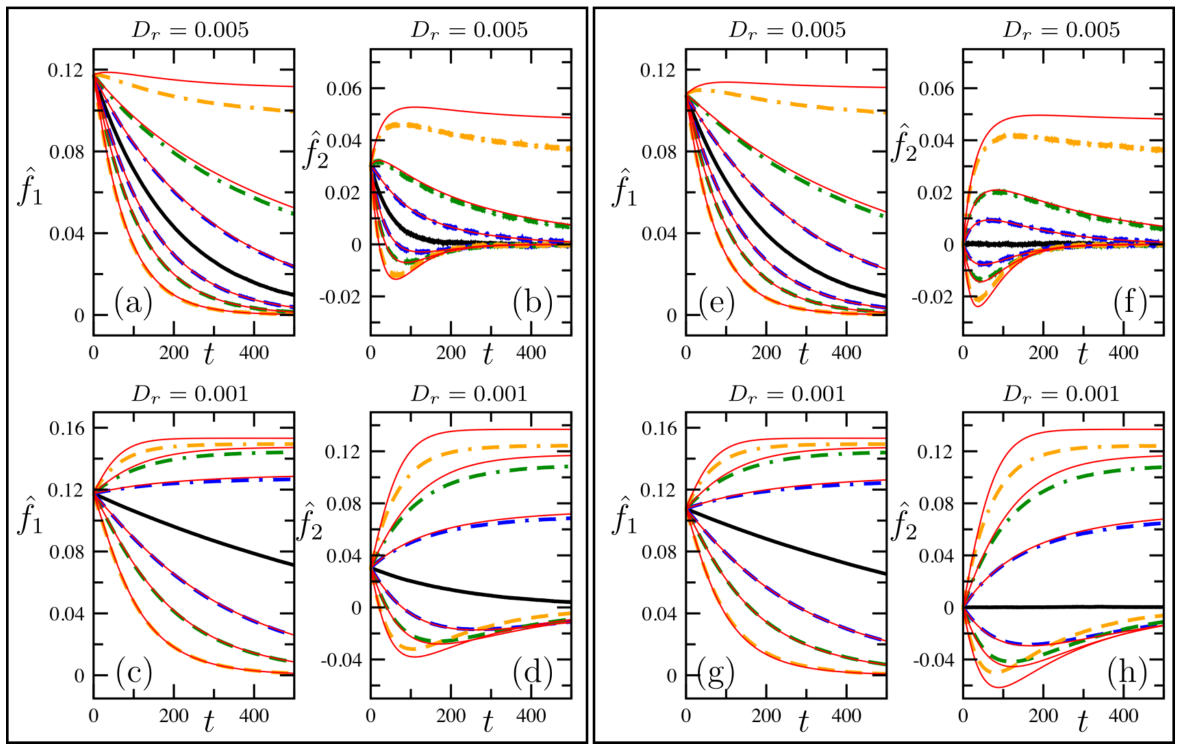}
\caption{
Evolution of $\hat f_1$ and $\hat f_2$ for Model I
at $M=0.1$ with varying coupling strength.
Panels (a)--(d) use the single top-hat initial
distribution, and panels (e)--(h) use the
bimodal wrapped Gaussian with $\theta_0=\pi/4$;
distribution parameters are given in
Table~\ref{tab:initial_distributions}.
The upper and lower rows correspond to
$D_r=0.005$ and $0.001$.
Within each group, the left and right columns
show $\hat f_1$ and $\hat f_2$.
Simulation results are dashed lines for
$\Gamma=\pm0.04$ (blue), $\pm0.08$ (green),
and $\pm0.15$ (orange); black solid lines
represent $\Gamma=0$.
Mean-field predictions are red solid lines.
Anti-alignment accelerates polar relaxation,
whereas alignment slows the decay or produces
a nonzero long-time mode. Deviations are more apparent for stronger
positive coupling, particularly at $D_r=0.005$.
Common simulation parameters are given in
Section~\ref{subsec:simulation_setup}.
\label{fig5}}
\end{figure}

The preceding results focus on anti-alignment.
We now vary both the magnitude and sign of
$\Gamma$ at fixed $M=0.1$.
Figure~\ref{fig5} compares the first two modes
for top-hat and bimodal wrapped-Gaussian
initial conditions at two noise strengths.

For negative coupling, increasing $|\Gamma|$
accelerates the decay of $\hat f_1$ relative to
the noninteracting case.
Positive alignment slows the decay and,
when sufficiently strong relative to diffusion,
produces a nonzero long-time polar mode.
Reducing the noise increases the long-time
values of $\hat f_1$ and $\hat f_2$ in the ordered regime.
For fixed negative coupling, it slows the
relaxation of $\hat f_1$.
The second mode exhibits additional transient
structure through its nonlinear coupling
to other harmonics. Both initial distributions show the same
systematic dependence on coupling and noise.
Mean field captures the main trends, although
deviations are apparent for stronger positive
coupling.

We next examine the onset of polar order
through linear stability and compare its
predicted threshold with simulation estimates.

\section{Onset and stability of polar order} \label{sec:order}
The transient relaxation at anti-aligning coupling considered in Sec.~\ref{sec:results} is a favorable setting for mean-field theory: the system is homogeneous by construction, and anti-alignment disfavors the buildup of correlations. The flocking transition is the opposite case. In Vicsek-class models, the transition is discontinuous and proceeds through inhomogeneous band states~\cite{gregoire2004,chate2008,solon2015}, and correlations are expected to matter near threshold. A mean-field analysis nevertheless answers two questions that bear directly on the role of the normalization: how the threshold for polar order depends on density, and whether the homogeneous ordered state is stable against the density modulations that seed band formation. We address the first in Sec.~\ref{subsec:critical_noise} and the second in Sec.~\ref{sec:linear_stability}.

\subsection{Mean-field prediction of the critical rotational noise}
\label{subsec:critical_noise}

For $\Gamma>0$, the homogeneous theory predicts
the onset of polar order through the instability
of the isotropic distribution,
$f(\theta)=1/(2\pi)$.
This state has $\hat f_0=1/(2\pi)$ and $\hat f_m=0$
for $m\ne0$.
Linearizing Eq.~\eqref{eq:P1}, the product
$\hat f_1\hat f_2$ does not contribute at first order,
and the polar-mode equation becomes
\begin{equation}
\partial_t\hat f_1
=
\left[
-D_r+\frac{\Gamma_{\mathrm{eff}}(M)}{2}
\right]\hat f_1.
\label{eq:P1_linear_stability}
\end{equation}
Thus, within the linear approximation,
$\hat f_1(t)=\hat f_1(0)e^{\lambda_1t}$,
with $\lambda_1=-D_r+\Gamma_{\mathrm{eff}}(M)/2$.
The instability threshold is
\begin{equation}
D_r^c(M)
=
\frac{\Gamma}{2}(1-e^{-M}),
\qquad \Gamma>0.
\label{eq:DRcritical}
\end{equation}
Above this threshold, polar perturbations decay;
below it, they grow and polar order can develop.

In the dilute limit,
\begin{equation}
D_r^c
=
\frac{\Gamma}{2}
\left[
M-\frac{M^2}{2}+\mathcal O(M^3)
\right]
\simeq\frac{\Gamma M}{2},
\qquad M\ll1,
\label{eq:DRcritical_dilute}
\end{equation}
whereas at high neighbor number,
\begin{equation}
D_r^c\longrightarrow\frac{\Gamma}{2},
\qquad M\gg1.
\label{eq:DRcritical_dense}
\end{equation}
The threshold therefore increases from its
dilute-limit value and saturates as empty
neighborhoods become negligible.

We further compute the critical noise $D_r^c$ in the agent based model as discussed in Appendix~\ref{app:a}. Figure~\ref{fig6}(a) shows the variance of the order parameter $\Omega$, 
\begin{equation}
\Omega(t)
=
\frac{1}{N}
\left|\sum_{i=1}^{N}\bm e_i(t)\right|,
\label{eq:polar_order_parameter}
\end{equation}
versus $D_r$, from the peak of which we estimate the critical noise $D_r^c$. The inset of Fig.~\ref{fig6}(a) shows the average order parameters $\langle \Omega\rangle$ versus $D_r$, the vertical dashed line indicates $D_r^c$, estimated from the variance. 
Fig.~\ref{fig6}(b) compares
the estimated $D_r^c$ from ABM simulations (open circles) and the mean field theory prediction, as in Eq.~\eqref{eq:DRcritical}.
Agreement is approximate at low and high
neighbor number, with larger discrepancies at
intermediate $M$. The theory nevertheless captures the overall
crossover from a dilute density-dependent
threshold to a saturated high-density value. {We deliberately use relatively small system sizes $N$ in the simulations underlying Fig.~\ref{fig6}. We focus here on the effects of non-additivity and, therefore, limit ourselves to the emergence of order in spatially homogeneous states. The actual criticality follows a route of microphase separation, i.e. density fluctuations are relevant and will non-linearly renormalize the threshold. In small system sizes these density fluctuations are absent (see also the explicit analysis from the ordered state below) allowing for a direct comparison with the homogeneous mean-field scenario. To this end, it is also important to note that while we use asymptotic expressions for large $N$ to simplify notation, the kinetic theory itself is not subject to any constraints with respect to the system size. The analysis is therefore not subject to finite-size effects in the usual sense, but the criticality is affected by the finite size which in this case allows for a direct comparison with a simpler version of the theory.}

Previous work on a similarly non-additive model (cf. the previous discussion on the inclusion of the focal particle) in ref. \citenum{Chepizhko2021} derived a mean field prediction of $D_r^c/\Gamma = 1/2$ in the large density limit. The systematic derivation in this work extends this to the entire $M$ range.

\begin{figure}[bt]
\includegraphics[width=.62\linewidth]{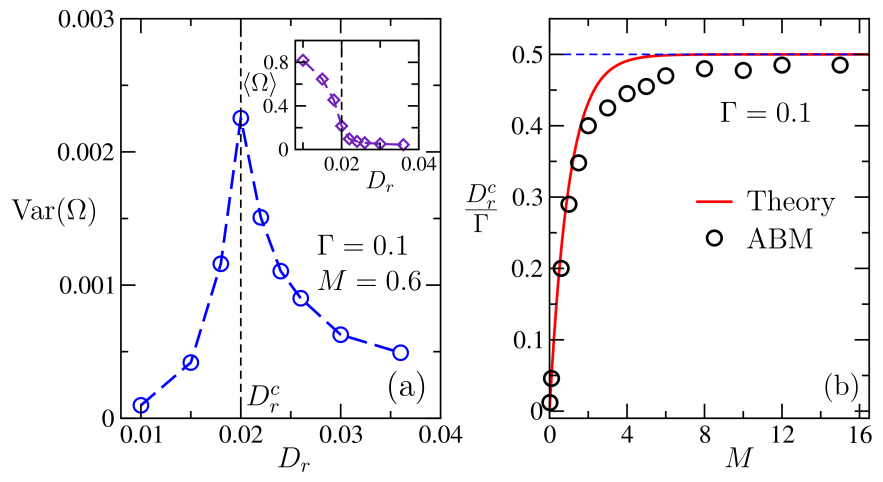}
\caption{
Critical rotational noise for Model I at
$\Gamma=0.1$.
(a) Variance of the polar order parameter
defined in Eq.~\eqref{eq:polar_order_parameter}
versus $D_r$ for $M=0.6$.
The vertical black dashed line marks the
approximate threshold estimated from the
variance peak; the inset shows the mean
polar order.
(b) Scaled critical noise $D_r^c/\Gamma$
versus $M$. The red solid line is the
mean-field prediction in
Eq.~\eqref{eq:DRcritical}, and black open
circles are simulation estimates.
The horizontal black dashed line marks
the high-neighbor number limit of $1/2$.
Agreement is approximate at low and high
neighbor number, with larger deviations at
intermediate $M$.
The sampling and averaging procedure is
described in Appendix~\ref{app:a}. 
\label{fig6}}
\end{figure}

\subsection{Linear stability of the homogeneous ordered state}
\label{sec:linear_stability}

The instability of the isotropic state determines where polar order first appears, but not the form it takes. In Vicsek-class models, the homogeneous ordered state that would grow from this instability is itself unstable near threshold to density modulations along the direction of motion. This longitudinal instability is the linear precursor of band formation. It was first obtained from binary-collision Boltzmann theory~\cite{bertin2006,bertin2009} and phenomenological hydrodynamics~\cite{Mishra2010}, and later from the Enskog-type theory of the discrete-time Vicsek model~\cite{Ihle2011,Ihle2013}, where at large density the ordered state restabilizes closer to threshold~\cite{Ihle2015}. Its origin is the coupling between local density and polar order. Since the alignment coefficient changes sign at a density-dependent threshold, a local excess of density enhances local order, and the resulting ordered region travels and recruits particles~\cite{bertin2009,Mishra2010,Caussin2014}. The nonlinear traveling solutions seeded by this instability, from periodic density waves to solitary bands, have been characterized in detail~\cite{Caussin2014,solon2015pre}.
 
For the normalized model, this density--order coupling is precisely what is at stake. Chepizhko et al.\ observed bands with normalized but not with additive torques~\cite{Chepizhko2021}, which is the opposite of what the coupling suggests at the mean-field level. If $n_i$ is replaced by its local mean, which is proportional to the local density, the normalization removes the density dependence of the alignment term, and the threshold becomes density independent, $D_r^c/\Gamma=1/2$~\cite{Chepizhko2021}. The density--order coupling is then present only for additive torques, whose alignment term grows linearly with density. With the fluctuating normalization retained, the alignment coefficient of Model~I depends on the local mean neighbor number through $1-e^{-M}$: linearly in the dilute limit, as for the additive models, but saturating at high density. Models~I--III share the same homogeneous mode equations up to $\Gamma_{\mathrm{eff}}$, so their homogeneous ordered states at equal reduced noise coincide. They differ, however, in how the alignment coefficient responds to a density perturbation, linearly for Models~II and III and sublinearly for Model~I. The longitudinal stability of the ordered state therefore isolates the effect of the normalization on the spatial dynamics. Transverse perturbations, which Chepizhko et al. invoke to explain the absence of bands with additive torques~\cite{Chepizhko2021}, are left for future work.

We investigate the linear stability of the homogeneous
polar-ordered state against longitudinal perturbations,
with the wavevector parallel to the mean polarization.
Retaining the angular Fourier modes $m=0,1,2$ and the
nonlocal interaction kernel, we introduce perturbations
$\delta\hat F_m\exp(ikx+\omega t)$ about the homogeneous
stationary solution. Linearization yields a $3\times3$
eigenvalue problem, whose dispersion relation determines
the growth rate $\omega_R=\mathrm{Re}(\omega)$. The details of the
derivation are presented in Appendix~\ref{app:b}. 

\begin{figure}[tbh]
  \centering
\includegraphics[width=\linewidth]{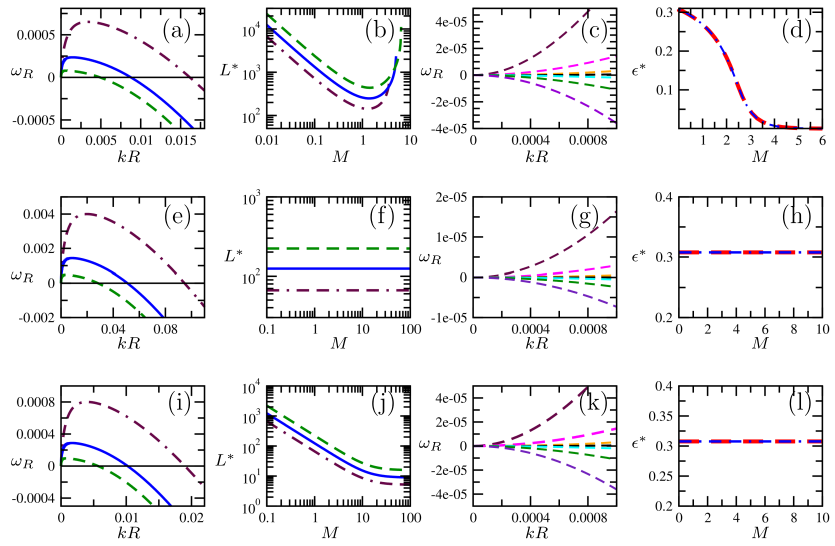}
\caption{
Linear stability of longitudinal perturbations in the three alignment models.
(a)--(d) Model I; (e)--(h) Model II; and (i)--(l) Model III.
(a) Real part of the growth rate, $\omega_R=\operatorname{Re}(\omega)$,
as a function of the dimensionless wavenumber $kR$ for
$\eps=10^{-2}$ (maroon dashed),
$10^{-3}$ (blue solid), and
$10^{-4}$ (green dashed), at fixed $M=0.2$.
The horizontal black line denotes $\omega_R=0$.
The nonzero crossing, $k=k^*$, marks the upper boundary
of the long-wavelength unstable band and shifts toward smaller
wavenumbers as $\eps$ decreases.
(b) Characteristic instability length,
$L^*=2\pi/k^*$, as a function of $M$ for the same
values of $\eps$ as in (a).
The divergence of $L^*$ occurs as $M$ approaches
the corresponding critical density $M_0(\eps)$
from below, where the unstable wavenumber interval
contracts toward $k=0$.
(c) Growth rate $\omega_R$ versus $kR$ at $M=0.2$
for reduced noise values around the long-wavelength
stability threshold $\eps^*$:
$\eps=0.8\eps^*$ (maroon),
$0.95\eps^*$ (magenta),
$\eps^*$ (black),
$1.01\eps^*$ (cyan),
$1.05\eps^*$ (green), and
$1.2\eps^*$ (indigo).
The threshold is defined by
$\mathcal{D}(\eps^*,M)=0$, where
$\omega_R(k)=\mathcal{D}k^2+O(k^4)$.
For $\eps<\eps^*$, $\mathcal{D}>0$,
corresponding to a long-wavelength instability,
whereas for $\eps>\eps^*$,
$\mathcal{D}<0$, indicating stability in the
strict $k\rightarrow0$ limit.
(d) Threshold $\eps^*$ as a function of $M$,
obtained analytically from
$\mathcal{D}(\eps^*,M)=0$ (red)
and independently from the small-wavenumber
behavior of the full cubic dispersion relation (blue).
Panels (e)--(h) and (i)--(l) present the corresponding
analyses for Models II and III, respectively.}
\label{fig:linear_stability}
\end{figure}

Figure~\ref{fig:linear_stability} summarizes the
stability analysis for Models I--III. For Model I,
Fig.~\ref{fig:linear_stability}(a) shows that the
longitudinal density mode is unstable over a finite
interval of small wavenumbers, with $\omega_R>0$.
The upper cutoff $k^*$ decreases as the reduced noise
$\eps=1-D_r/D_r^c$ approaches zero from above,
indicating a progressive suppression of the unstable
wavenumber range near the ordering threshold.
The corresponding characteristic length
$L^*=2\pi/k^*$ is shown in
Fig.~\ref{fig:linear_stability}(b). At fixed $\eps$, we find both numerically as well  as analytically within our mean-field theory that
\begin{align}
L^* &\sim (M_0-M)^{-1/2}
\end{align} diverges as the density parameter $M$ approaches
a finite critical value $M_0(\eps)$ from below (ordered polar state). As we show in the appendix, this divergence is fairly generic for non-additive models, but does not occur in additive models. This has not been seen in the standard Vicsek model and we suspect that it might be an artefact of the mean-field approach and, therefore, is a strong incentive for further studies.

A distinct change in the long-wavelength behavior
occurs at larger $\eps$, as illustrated in
Fig.~\ref{fig:linear_stability}(c). The threshold
$\eps^*(M)$ is defined by
$\mathcal{D}(\eps^*,M)=0$. For
$\eps<\eps^*$, $\mathcal{D}>0$ and
long-wavelength perturbations grow, whereas for
$\eps>\eps^*$, $\mathcal{D}<0$ and
sufficiently long-wavelength perturbations decay.
Importantly, this change does not necessarily imply
complete linear stability, since unstable modes at
finite wavenumbers far from the expansion point $k=0$ may persist. The density-dependent
threshold $\eps^*(M)$, obtained from the analytical
condition $\mathcal{D}=0$, agrees with the numerical
small-wavenumber behavior of the full dispersion
relation [Fig.~\ref{fig:linear_stability}(d)].

The corresponding results for Models II and III are
presented in Figs.~\ref{fig:linear_stability}(e)--(h)
and (i)--(l), respectively. Unlike Model I, their
density-independent normalization of the linearized
alignment coefficients yields a (by construction) common long-wavelength
threshold, $\eps^*=4/13$, independent of $M$. The particular value is subject to the closure procedure, the independence of $M$ however is not. 
Consequently, the density-driven divergence of $L^*$
found in Model I is absent at fixed $\eps$ in
these two models. Nevertheless, all three models
exhibit a change from long-wavelength growth to
long-wavelength damping as $\eps$ crosses
$\eps^*$. These results demonstrate how the
normalization of the alignment interaction controls
the density dependence of the longitudinal instability,
while the distinction between long-wavelength and
finite-wavenumber stability remains essential.

\begin{figure}[bt]
  \centering
\includegraphics[width=.62\linewidth]{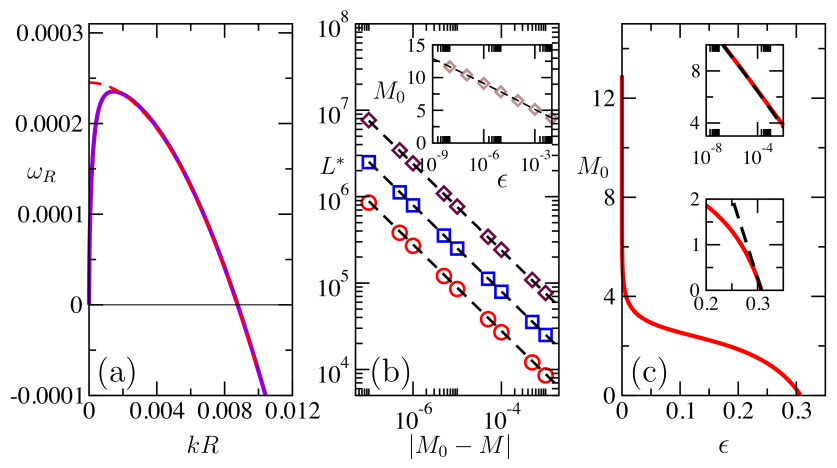}
\caption{
(a) Growth rate $\omega_R$ of a longitudinal density fluctuation in the ordered phase versus the dimensionless wavenumber $kR$ (solid purple lines) for $\epsilon=10^{-3}$ and $\Gamma=0.1$. There is a narrow window of long-wavelength wave numbers for which we find the system to be unstable against such perturbations. The size of this window is found to decay with increasing density. It is apparent that an expansion around $k=0$ has limited information about the shape at the upper end of this instability window $k^*$. Using numerical regression, we can reproduce the large $k$ approximation $\omega_R=c_0+c_1k^2$ found for the discrete Vicsek model~\cite{Ihle2015}. Our best parameters are $c_0=2.45 \times 10^{-4}$ and $c_1=-3.1882$, shown in (red dashed line). (b) The maximum wave number $k^*$ corresponds to a minimal system size $L^*$ necessary for this instability to be observable. We find that it diverges at finite density. We show $L^*$ versus $|M_0-M|$ for $\epsilon=10^{-2}$ (red), $10^{-3}$ (blue) and $10^{-4}$ (maroon). The black dashed lines indicate power law divergences $L^* \sim |M_0-M|^{-1/2}$. The inset shows the numerically inferred $M_0(\epsilon)$ versus $\epsilon$  from  numerical solution of the dispersion relation (symbols), while the dashed line is the analytical prediction. (c) Analytical prediction for the boundary of the stability $M_0$ as a function of the distance to criticality with insets showing the behavior for asymptotically small and large values of $\eps$, cf.~Fig.~\ref{fig:m0eps} in the appendix.  Further explanations are given in the main text and the appendix.
\label{fig6_new}}
\end{figure}

A summary of these findings is given in Fig.~\ref{fig6_new} for the non-additive Model~I. {The instability is a long-wavelength instability of oscillatory type II~\cite{crossgreenside}. Since the density is conserved, the unstable band extends down to $k=0$. Unlike in spinodal decomposition, however, the unstable perturbations propagate with a non-vanishing speed $c$, see eq. \eqref{eq:app_cD}, and therefore seed traveling waves rather than coarsening clusters. These traveling waves of the linear theory are a precursor to the actual traveling bands in Vicsek-type models~\cite{bertin2009,Mishra2010,Caussin2014}.}  Remarkably, we find that the size of this window is density dependent, which means that the system size necessary to observe the onset of instability diverges at a finite density. We can analytically predict this stability boundary $M_0$ and it will be subject of future work to explore to which extent this survives in higher order theories. This is a feature that will be present in any non-additive model (in the sense that $s\neq 1$ in the notation of the appendix), but absent in any additive model. Thus, we can see that these are not mappable onto each other already  an mean-field level, strongly hinting towards these model classes belonging to different universalities. 

\section{Conclusion}

We have derived the mean-field kinetic theory for
two-dimensional self-propelled particles with alignment
or anti-alignment normalized by the instantaneous neighbor
number. Starting from the $N$-particle Fokker--Planck
equation, we group the interaction term by local neighbor number
before applying molecular chaos, retaining the fluctuating
normalization explicitly. For homogeneous states, the
effective coupling $\Gamma(1-e^{-M})$, with $M$ the mean
neighbor number, connects the dilute behavior $\Gamma M$
to the saturated high-neighbor number value $\Gamma$.

The comparison with agent-based simulations delineates the range of the closure. For anti-aligning coupling, the transient relaxation of the angular Fourier modes agrees quantitatively at high rotational noise and low neighbor number, where encounters are short and rare. Deviations grow at low noise and intermediate neighbor number and appear first in the higher angular harmonics, which are therefore a more sensitive test than the polar mode alone. The comparison of Models~I--III shows that the normalized model behaves like the additive model with fixed coupling $\Gamma$ in the dilute limit and like the additive model with coupling $\Gamma/M$ at high density, while all three differ at intermediate $M$. {Thus, molecular chaos is quantitatively reliable when correlations created in any single encounter decay before affecting the next which is the case at sufficient noise and away from intermediate neighbor numbers. This is most evident in using the nematic initial conditions where the mean-field interaction term vanishes identically and the observed neighbor-number dependency of the relaxation is caused solely by correlations.}

For aligning coupling, the instability of the isotropic state gives the threshold $D_r^c=\Gamma(1-e^{-M})/2$. It recovers the high-density limit $\Gamma/2$ obtained by replacing the neighbor number by its mean~\cite{Chepizhko2021} and extends it to finite neighbor number, where that replacement fails. Simulations reproduce the crossover from the dilute to the saturated regime, with the largest deviations at intermediate $M$. Whether the focal particle is counted in the normalization does not affect the high-density limit but halves the coupling in the dilute limit, which has to be taken into account when comparing with other implementations.

The linear stability of the homogeneous ordered state shows most clearly how the normalization affects the spatial dynamics. In reduced units, the dispersion relations of all three models depend on the reduced noise $\eps$ and on a single further parameter, the logarithmic derivative $s=\mathrm d\ln\Gamma_{\mathrm{eff}}/\mathrm d\ln M$, which measures how strongly the local alignment responds to a change of the local neighbor number. For the additive models, $s=1$, so their longitudinal stability cannot depend on density. The long-wavelength instability, the linear precursor of band formation, then terminates at a boundary neighbor number $M_0(\eps)$, on approach to which the instability length diverges as $L^*\propto(M_0-M)^{-1/2}$. Thus, the homogeneous dynamics of the normalized model becomes indistinguishable from that of an additive model with rescaled coupling at high density, but its response to density perturbations does not, and no reparametrization of density and coupling maps one onto the other even at the mean-field level. This sheds new light on the observation that normalized interactions lack a density--order coupling at high densities on the mean-field level~\cite{Chepizhko2021}: with the fluctuating normalization retained, the coupling is present at any finite density and vanishes only in the high-density limit. At the same time, the longitudinal instability persists for additive torques and therefore cannot by itself explain why bands are observed for normalized but not for additive interactions~\cite{Chepizhko2021}. Transverse perturbations and the nonlinear traveling solutions of the kinetic equation~\cite{Caussin2014,solon2015pre} are natural next steps. The analysis also relies on the three-mode closure, which is controlled near the ordering threshold; the value $\eps^*=4/13$ of the additive models and the behavior of $M_0$ far from threshold will depend on the truncation, whereas the independence of density for additive models does not.

The remaining discrepancies with the simulations, at intermediate neighbor number and low noise, and the nematic test point to correlations as the main missing ingredient. A Landau-like extension~\cite{Patelli2021,Boltz2024_entropy} or a ring-kinetic treatment~\cite{kursten2021} that retains pair correlations is the obvious route. Within the present framework, this amounts to relaxing the assumption that the neighbor statistics seen from the focal particle are Poissonian and independent of its state. 

Beyond active matter, these results bear on the kinetic theory of complex fluids more generally. In complex fluids, non-Newtonian behavior arises because constitutive relations and transport coefficients depend on the microstructure, and kinetic theory is the tool that derives them from the dynamics of the constituents. Its standard machinery, from the Boltzmann equation to the BBGKY hierarchy, is often framed in a way that rests on pairwise additive interactions with genuine many-body contributions entering as corrections~\cite{Kreuzer1981,Balescu1997}. Effective interactions obtained by coarse-graining are, however, generically state dependent and non-additive~\cite{louis2002,likos,rudzinski2015}. Thus, we find that the theory of more general fluids is still progressing.

\begin{acknowledgments}
We thank the University Computer Centre of the University of Greifswald for providing access to the Brain computing cluster. The work of H-H.B. was funded by the Deutsche Forschungsgemeinschaft (DFG, German Research Foundation) -- 587108963.
\end{acknowledgments}

\bibliography{ref_final}

\pagebreak

\appendix

\section{Mode relaxation for different initial distributions} \label{app:additional}

\begin{figure}[tbh]
\includegraphics[width=\linewidth]{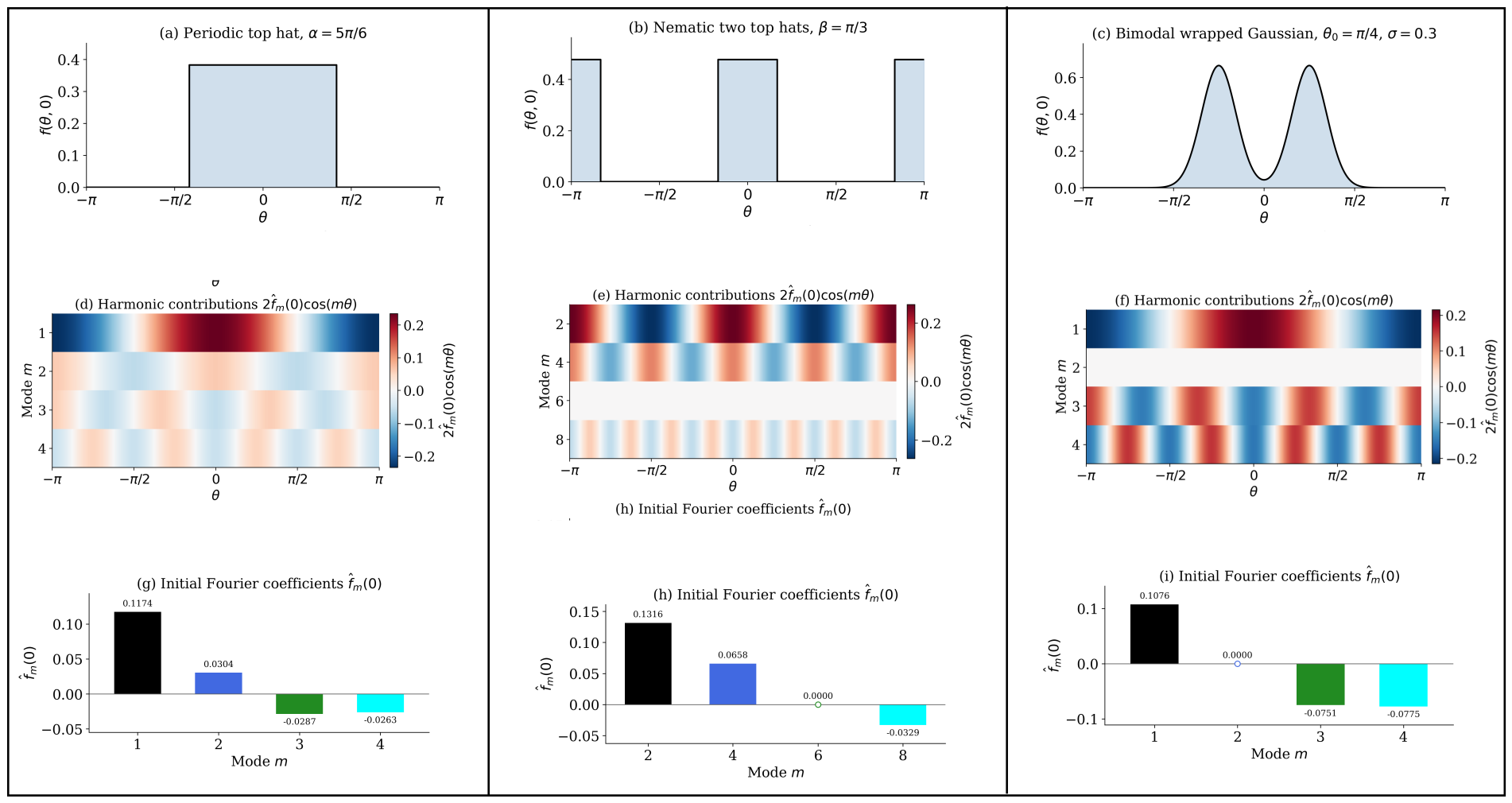}
\caption{
Initial angular distributions and their Fourier representations.
The left, middle, and right columns correspond to the single
top hat ($\alpha=5\pi/6$), nematic two top hats ($\beta=\pi/3$),
and bimodal wrapped Gaussian ($\sigma=0.3$, $\theta_0=\pi/4$),
respectively.
(a)--(c) Normalized angular distributions $f(\theta,0)$.
(d)--(f) Color maps of the harmonic contributions
$2\hat{f}_m(0)\cos(m\theta)$.
(g)--(i) Corresponding initial Fourier coefficients
$\hat{f}_m(0)$.
The displayed modes are $m=1,\ldots,4$ for the single top hat
and wrapped Gaussian, and $m=2,4,6,8$ for the nematic
distribution, whose odd modes vanish.
\label{fig0}}
\end{figure}

\begin{figure}[tbh]
  \centering
\includegraphics[width=\linewidth]{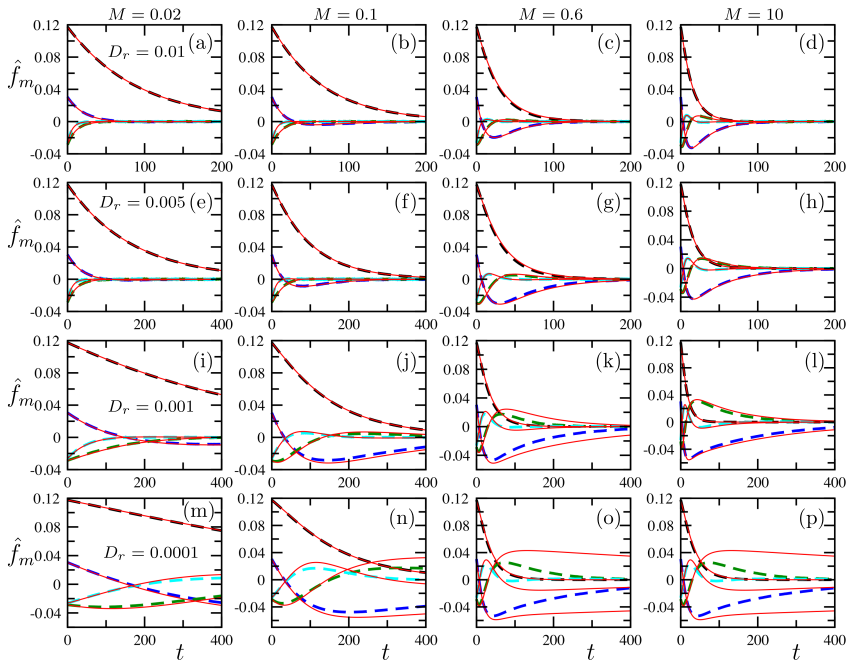}
\caption{
Evolution of the first four modes of Model I
from the single top-hat initial distribution.
Simulation results are dashed lines:
black for $\hat f_1$, blue for $\hat f_2$, green for $\hat f_3$,
and cyan for $\hat f_4$.
Mean-field predictions are red solid lines.
The columns represent $M=0.02$, $0.1$, $0.6$,
and $10$, while the rows correspond to
$D_r=0.01$, $0.005$, $0.001$, and $0.0001$,
from top to bottom.
Agreement is generally better at higher noise
and lower neighbor number. At lower noise,
deviations are more pronounced in the higher
harmonics, particularly at intermediate $M$;
agreement improves again for some modes at
high neighbor number.
Common parameters are specified in
Section~\ref{subsec:simulation_setup}, and
the initial distribution is given in
Table~\ref{tab:initial_distributions}.
\label{fig2}}
\end{figure}

\begin{figure}[tbh]
  \centering
\includegraphics[width=\linewidth]{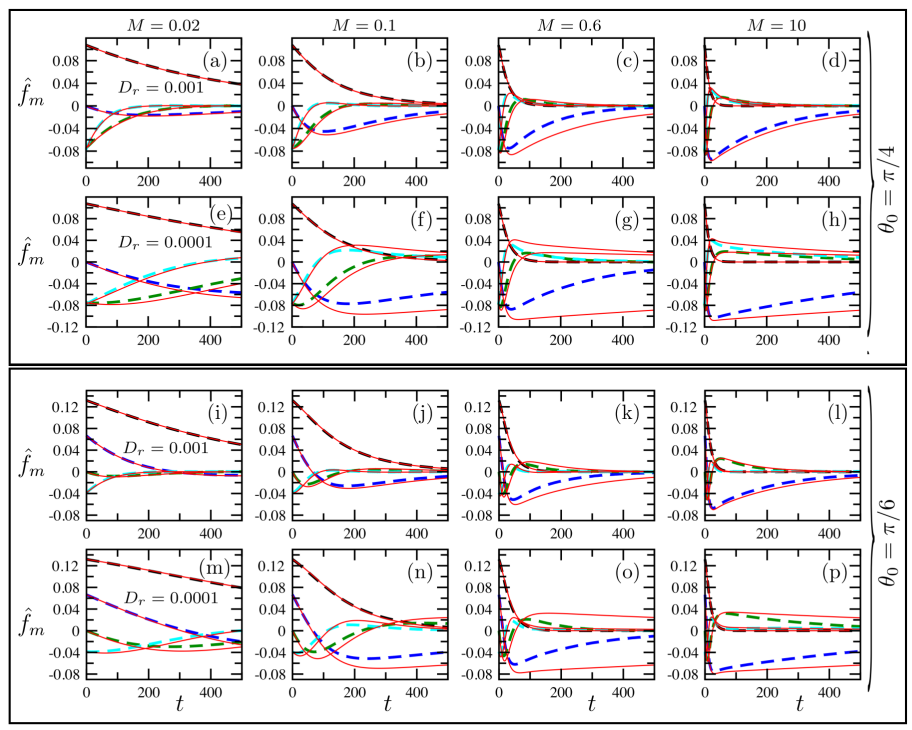}
\caption{
Evolution of the first four modes of Model I
from the bimodal wrapped-Gaussian distribution
in Table~\ref{tab:initial_distributions}.
Panels (a)--(h) use $\theta_0=\pi/4$, with
$\hat f_2(0)=0$, and panels (i)--(p) use
$\theta_0=\pi/6$, with $\hat f_3(0)=0$.
Within each group, the upper and lower rows
correspond to $D_r=0.001$ and $0.0001$.
The columns represent $M=0.02$, $0.1$, $0.6$,
and $10$.
Simulation results are dashed lines:
black for $\hat f_1$, blue for $\hat f_2$, green for $\hat f_3$,
and cyan for $\hat f_4$; mean-field predictions
are red solid lines.
The initially vanishing modes develop through
nonlinear harmonic coupling.
Agreement is generally better at low neighbor number
and higher noise, with larger deviations at
lower noise, particularly for $\hat f_2$ at
intermediate $M$.
Common simulation parameters are given in
Section~\ref{subsec:simulation_setup}.
\label{fig3}}
\end{figure}

In this appendix, we present data from the agent-based simulations that are described and used in the main text, but not shown there in order to keep the presentation focused. Figure~\ref{fig0} offers a graphical representation of the used initial conditions, cf.~Tab.~\ref{tab:initial_distributions}. Figure~\ref{fig2} shows the first four Fourier modes of Model~I for the single top-hat initial distribution over the full range of mean neighbor numbers and rotational noise strengths. Figure~\ref{fig3} shows the corresponding data for the two bimodal wrapped-Gaussian initial distributions. The trends stated in Sec.~\ref{sec:results} can be read off directly from these figures: agreement with mean field is best at high noise and low $M$, while deviations grow at low noise and intermediate $M$, predominantly in the higher harmonics. Simulation parameters and the numerical solution of the mode equations are as described in Sec.~\ref{subsec:simulation_setup}

\section{Corrections to mean-field} \label{app:corrections}
\begin{figure}
\includegraphics[width=.62\linewidth]{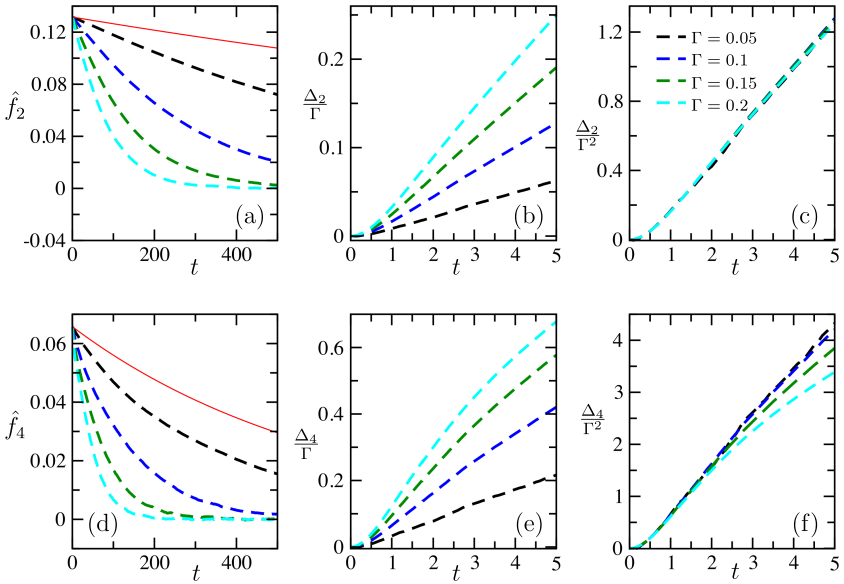}
\caption{Numerical investigation of the corrections to the mean-field relaxation prediction. We use the nematic two-top-hat distribution, cp.~fig.~\ref{fig4}, with $M=0.6$ and $D_r=10^{-4}$. Panels (a) to (c) show data for the nematic mode $\hat{f}_2$ and (d) to (f) the corresponding data for the tetratic mode $\hat{f}_4$. The left column shows the empirical relaxation data from simulations for various coupling strengths $\Gamma$ (thick dashed lines, key in panel (c) applies to all panels). We analyze the deviation to the free diffusive prediction (solid red line in (a), (d)) in eq.~\eqref{eq:nematic_diffusive_modes}. The middle column assumes a linear scaling with the coupling strength as would be the case if the mean-field theory is off. This is also the na\"ive expectation in the case of relevant spatial fluctuations. We see that this does not describe the data at all. The right column assumes quadratic scaling in the coupling strength and we see a clear collapse. This quadratic dependence on the coupling strength is a clear indicator of the relevance of correlations. For \(m=2,4\), we define the  deviation from free rotational diffusion as \(\Delta_m(t)=\ln(\hat{f}_m(0)e^{-m^2D_rt}/\hat{f}_m(t))\), where \(\hat{f}_m(t)\) is the measured mode amplitude and $t$ is restricted to short times before any zero crossings in the empirical modes.
A positive \(\Delta_m\) indicates that the measured amplitude lies below the free-diffusion prediction, while a negative \(\Delta_m\) indicates that it lies above.
\label{fig:deviationsfrommf}
}
\end{figure}

{The observed deviations in the relaxation behavior in the data of the main text and App.~\ref{app:additional} can in principle have two origins: the assumption of spatial homogeneity could be unjustified or the deviations are higher-order in the coupling and, thus, might be a manifestation of the build-up of correlations neglected under the assumption of molecular chaos. As we employ anti-aligning coupling in the relaxation studies, there is no clear mechanism for long wavelength patterning and, in fact, density fluctuations are suppressed in this regime for asymptotically small noise~\cite{boltz2025}.  There is an anti-alignment based mechanism that induces spatial patterns~\cite{escaff2024b,escaff2024}. However, the threshold found by \citeauthor{escaff2024b}~\cite{escaff2024b} is roughly $\Gamma \approx -3$ in our notation and, thus, substantially larger than the values we use here. This is corroborated by the empirical observation that we do not find any visual evidence for spatial patterning. Conversely, we show in Fig.~\ref{fig:deviationsfrommf} that we can consistently explain the deviations as $\Gamma^2$ contributions to the kinetic equation. This is the level that a Landau kinetic description would contain.}

\section{Numerical estimation of critical noise} \label{app:a}
\label{app:criticalnoise}
We estimate the critical noise for Model I at
$\Gamma=0.1$ using different $M$, with the common parameters
specified in Section~\ref{subsec:simulation_setup}.
For each $(M,D_r)$, positions are sampled
independently and uniformly within the domain,
and orientations are sampled uniformly from
$[0,2\pi)$.
The system is evolved up to
$t_{\mathrm{eq}}=10^5$, corresponding to
$10^8$ integration steps, before measurements.

We collect $N_p=10^4$ measurements at intervals
of $0.1$ time units.
For each realization, we calculate
\begin{equation}
\operatorname{Var}_t(\Omega)
=
\langle\Omega^2\rangle_t
-\langle\Omega\rangle_t^2,
\label{eq:temporal_variance}
\end{equation}
where the temporal averages use the recorded
measurements. The variance is averaged over $100$ independent realizations
for $M\leq1$ and $50$ for $M>1$.
Repeating the procedure over $D_r$ gives
a variance curve whose visually identified
peak provides an approximate critical-noise
estimate. This finite-system criterion is
used to compare the simulated crossover
with the homogeneous instability threshold.

\section{Nonlocal longitudinal stability of the homogeneous polar state}
\label{app:linear_stability} \label{app:b}

We examine the stability of the homogeneous polar-ordered state against
longitudinal spatial perturbations, retaining the finite interaction
radius in the mean-field kinetic equation.
The mean polarization and perturbation wavevector are
chosen along the $x$ axis.
We restrict the calculation to the reflection-symmetric
angular sector and retain modes $m=0,1,2$, setting
$\hat F_m=0$ for $|m|\geq3$.

\subsection{Nonlocal Fourier-mode equations}

We use the angular number density
$F(\bm r,\theta,t)=\rho(\bm r,t)f(\bm r,\theta,t)$,
where $f$ is normalized over orientation.
With the Fourier convention of
Eq.~\eqref{eq:Fourier_expansion},
\begin{equation}
 \hat F_m(\bm r,t)
 =\frac{1}{2\pi}\int_0^{2\pi}
 F(\bm r,\theta,t)e^{-im\theta}\,d\theta,
 \qquad
 \hat F_m=\rho\hat f_m,
 \qquad
 \rho=2\pi\hat F_0.
 \label{eq:app_fourier_def}
\end{equation}
We define the interaction-disk integrals as
\begin{equation}
 \hat G_m(\bm r,t)
 =\int_{|\bm s|<R}
 \hat F_m(\bm r+\bm s,t)\,d^2s,
 \qquad
 n_R(\bm r,t)
 =2\pi\hat G_0
 =\int_{|\bm s|<R}\rho(\bm r+\bm s,t)\,d^2s.
 \label{eq:app_neighbor_count}
\end{equation}
Here, $n_R$ is the mean neighbor number within the
molecular-chaos closure, rather than the instantaneous
microscopic count $n_i$.

For Model I, the neighbor number average derived in the main text
gives the mean-field angular drift
\begin{equation}
 T[F](\bm r,\theta,t)
 =\Gamma H(n_R)
 \int_{|\bm s|<R}d^2s
 \int_0^{2\pi}d\theta'\,
 F(\bm r+\bm s,\theta',t)\sin(\theta'-\theta)
 \label{eq:app_torque}
\end{equation}
with $H(n)=\frac{1-e^{-n}}{n}$ and $H(0)=1$. Fourier transformation of the nonlocal kinetic equation yields
\begin{align}
\begin{split}
 \partial_t\hat F_m
 +\frac{v_0}{2}[
 &(\partial_x-i\partial_y)\hat F_{m-1}
 +(\partial_x+i\partial_y)\hat F_{m+1}
 ]
 =-D_rm^2\hat F_m
 \\
 &+m\pi\Gamma H(n_R)
 \left(
 \hat G_1\hat F_{m-1}
 -\hat G_{-1}\hat F_{m+1}
 \right).\end{split}
 \label{eq:app_full_hierarchy}
\end{align}
This transformation introduces no additional approximation
beyond the mean-field closure.
In particular, the $m=0$ equation expresses particle-number
conservation.

\subsection{Homogeneous ordered state}

For a homogeneous state,
$\hat G_m^{(0)}=\pi R^2\hat F_m^{(0)}$ and
$n_R=M=\pi R^2\rho_0$.
We define
\begin{equation}
 A(\rho)
 =\frac{\pi\Gamma}{\rho}
 \left(1-e^{-\pi R^2\rho}\right),
 \qquad
 A_0=A(\rho_0).
 \label{eq:app_A_normalized}
\end{equation}
This function describes the coupling evaluated at a
uniform density.
For an inhomogeneous state, the nonlocal interaction
continues to depend on the disk-integrated density
through $n_R$.

Choosing the ordered direction along $x$ gives real
stationary coefficients with
$\hat F_{-m}^{(0)}=\hat F_m^{(0)}$ and
$\hat F_1^{(0)}>0$.
Within the three-mode closure, stationarity requires
\begin{equation}
 A_0\left(\hat F_0^{(0)}-\hat F_2^{(0)}\right)=D_r,
 \qquad
 A_0\left(\hat F_1^{(0)}\right)^2
 =2D_r\hat F_2^{(0)}.
 \label{eq:app_stationarity}
\end{equation}
Consequently,
\begin{equation}
 \begin{aligned}
 \hat F_0^{(0)}&=\frac{\rho_0}{2\pi},\\
 \hat F_2^{(0)}&=\hat F_0^{(0)}-\frac{D_r}{A_0},\\
 \hat F_1^{(0)}
 &=\left[
 \frac{2D_r}{A_0}
 \left(\hat F_0^{(0)}-\frac{D_r}{A_0}\right)
 \right]^{1/2}.
 \end{aligned}
 \label{eq:app_ordered_solution}
\end{equation}
For $\Gamma>0$ and $D_r>0$, the ordered branch exists when
$A_0\hat F_0^{(0)}>D_r$.
For Model I, this condition is
$\Gamma(1-e^{-M})>2D_r$, consistent with the homogeneous
instability threshold in Eq.~\eqref{eq:DRcritical}. The square root dependence of the order parameter is a hallmark of the mean-field approach employed here.

\subsection{Longitudinal perturbations}
We introduce perturbations
\begin{equation}
 \hat F_m(x,t)
 =\hat F_m^{(0)}
 +\delta\hat F_m e^{ikx+\omega t},
 \qquad
 \delta\hat F_{-m}=\delta\hat F_m,
 \qquad m=0,1,2.
 \label{eq:app_perturbation}
\end{equation}
The physical perturbation is the real part of this expression.
The amplitudes may be complex because of the spatial
Fourier representation; reflection symmetry refers to
their angular indices.

The Fourier transform of the interaction disk is
\begin{align}
 \int_{|\bm s|<R}e^{iks_x}\,d^2s
 &=2\pi\int_0^R sJ_0(ks)\,ds
 =\pi R^2W(kR),
 \nonumber\\
 W(z)&=\frac{2J_1(z)}{z},
 \qquad
 W(0)=1,
 \qquad
 W(z)=1-\frac{z^2}{8}+\mathcal O(z^4),
 \label{eq:app_W}
\end{align}
where $J_0$ and $J_1$ are Bessel functions of the first kind.
Thus, the perturbation amplitudes of the disk integrals satisfy
\begin{equation}
 \delta\hat G_m
 =\pi R^2W(kR)\delta\hat F_m,
 \qquad
 \delta n_R
 =2\pi^2R^2W(kR)\delta\hat F_0.
 \label{eq:app_delta_G}
\end{equation}

For compactness, write $W=W(kR)$ and define
\begin{equation}
 \begin{aligned}
 B&=A_0\hat F_1^{(0)},\\
 Q&=A_0'\hat F_1^{(0)}
 \left(\hat F_0^{(0)}-\hat F_2^{(0)}\right),\\
 P&=A_0'\left(\hat F_1^{(0)}\right)^2,
 \qquad
 \alpha_k=\frac{v_0k}{2},
 \end{aligned}
 \label{eq:app_abbreviations}
\end{equation}
where
\begin{equation}
 A_0'
 =\left.\frac{dA}{d\rho}\right|_{\rho_0}
 =\frac{\pi\Gamma}{\rho_0^2}
 \left[Me^{-M}-(1-e^{-M})\right].
 \label{eq:app_Aprime}
\end{equation}
The terms containing $A_0'$ account for the perturbation
of the neighbor number-dependent normalization.

Using Eq.~\eqref{eq:app_stationarity}, the interaction
contributions to the linearized $m=0,1,2$ equations are
\begin{align}
 \delta\mathcal I_1
 &=(B+2\pi QW)\delta\hat F_0
 +D_rW\delta\hat F_1-B\delta\hat F_2,
 \label{eq:app_lin_I1}\\
 \delta\mathcal I_2
 &=4\pi PW\delta\hat F_0
 +2B(1+W)\delta\hat F_1.
 \label{eq:app_lin_I2}
\end{align}
Combining these terms with spatial transport and rotational
diffusion gives
\begin{equation}
 \omega\delta\widehat{\boldsymbol F}
 =\mathsf L(k)\delta\widehat{\boldsymbol F},
 \qquad
 \delta\widehat{\boldsymbol F}
 =(\delta\hat F_0,\delta\hat F_1,\delta\hat F_2)^{\mathsf T},
\end{equation}
with
\begin{equation}
 \mathsf L(k)=
 \begin{pmatrix}
 0&-2i\alpha_k&0\\
 B+2\pi QW-i\alpha_k&D_r(W-1)&-B-i\alpha_k\\
 4\pi PW&2B(1+W)-i\alpha_k&-4D_r
 \end{pmatrix}.
 \label{eq:app_nonlocal_matrix}
\end{equation}
Setting $W=1$ recovers the local three-mode approximation. 

We can unify the discussion of the  different models by non-dimensionalization. We introduce $\overline{\omega}=\omega/D_r^c$ and $\overline{k}=kv_0/D_r^c$. Furthermore, we note that, we can write
\begin{align}
    B&= D_r^c \beta\\
    2\pi Q&= (s-1)(1-\eps) D_r^c \beta\\
    \pi P &= (s-1) \eps (1-\eps) D_r^c
\end{align}
with $\eps=1-D_r/D_r^c(M)$, $\beta=\sqrt{2\eps(1-\eps)}$ and $s=\partial_{\log M} \log\Gamma_{\text{eff}}$, such that $\rho A_0'/A_0=s-1$. In particular, we find that $s=1$ for models II and III, which are unsurprisingly identical in reduced units. For model I, we find $s=M/(\mathrm{e}^{M}-1)$. In the main text, we also discussed the variant that is inclusive of the focal particle, which would lead to $s_{\text{incl}}=(1-\mathrm{e}^{-M}-M\mathrm{e}^{-M})/(M-1+\mathrm{e}^{-M})$.  Thus, we find a reduced eigenvalue problem for $\overline{\omega}(\overline{k})$. The dispersion relations are found as the eigenvalues of 
\begin{equation}
 \mathsf M=
 \begin{pmatrix}
 0&-i \overline{k}&0\\
 \beta (1+(s-1)(1-\eps) \overline{W}) - i  \overline{k}/2 & (1-\eps)(\overline{W}-1) & -\beta - i \overline{k}/2 \\
 4\overline{W}(s-1)\eps(1-\eps)&2\beta (1+\overline{W})-i \overline{k}/2 &-4(1-\eps)
 \end{pmatrix}.
 \label{eq:app_nonlocal_matrix_red}
\end{equation}
Here, $\overline{W}=W(\overline{k} \overline{R})$ with $\overline{R}=D_r^c R/v_0$. This is a non-universal parameter that depends on the ratio of the effective persistence length at critical noise and the interaction length scale. This non-universality is only relevant at high wavenumbers and will be mostly unimportant.

The characteristic equation of this matrix is
\begin{subequations} \label{eq:redchar}
\begin{align}
0 &= \overline{\omega}^3 + a_2 \overline{\omega}^2 + a_1 \overline{\omega} + a_0 \\
 a_2 &= (1-\eps)\bigl(5-\overline W\bigr),\\
 a_1 &= 4(1-\eps)[1-(1-2\eps)\overline W]+\frac34\,\overline k^{\,2}
 +\frac{\mathrm i}{2}\,\beta\,\overline k\,[3+2\overline W-2(1-s)(1-\eps)\overline W],\\
 a_0 &= 2(1-\eps)\,\overline k^{\,2}[1-\eps(1-s)\overline W]
 +4\mathrm i\,\beta\,\overline k\,(1-\eps)[1-(1-s)(1-2\eps)\overline W],
\end{align}
\end{subequations}

Before tackling the full problem, we start with an expansion for small wave-numbers, i.e. we try to accurately describe the system at large lengthscales. For a nonzero ordered-state amplitude, we expand the
conserved density branch in dimensional units as
\begin{equation}
 \omega(k)
 =-ic\,k+\mathcal Dk^2+\mathcal O(k^3).
 \label{eq:app_smallk}
\end{equation}
Substitution into Eq.~\eqref{eq:redchar} gives, at orders
$k$ and $k^2$, respectively,
\begin{equation}
 c=v_0\sqrt{\frac{1-\eps}{2\eps}}\,[s+2\eps(1-s)],
 \qquad
 \mathcal D=\frac{v_0^2}{16D_r^c\eps^2}\,\mathcal N(\eps,s),
 \label{eq:app_cD}
\end{equation}
with
\begin{equation}
 \mathcal N(\eps,s)
 =2(1-\eps)(1-2\eps)(2-5\eps)\,s^2
 +\eps\bigl(13-52\eps+40\eps^2\bigr)\,s
 -2\eps\bigl(2-7\eps+10\eps^2\bigr).
 \label{eq:app_N}
\end{equation}

Although $W-1=\mathcal O(k^2R^2)$, its explicit contributions
to this eigenvalue enter only at order $k^3$ or higher (as is evident by the result not depending on $\overline R$).
In the characteristic equation, corrections to $a_1$
multiply $\omega=\mathcal O(k)$, corrections to $a_2$
multiply $\omega^2=\mathcal O(k^2)$, and those in $a_0$
are accompanied by at least one factor of $k$.
Consequently, the finite-radius convolution leaves
$c$ and $\mathcal D$ unchanged relative to the local
approximation within this closure, while modifying the
dispersion at finite wave number.

The boundary of stability of this long-wavelength branch is given by $\mathcal{D}\equiv 0$. We are therefore looking at the zero-set of $\mathcal{N}(\eps,s)$. In the additive models, we have $s=1$ for all M and $\mathcal{N}(\eps,1)=4-13 \eps$. For non-additive model, we can still solve it. In $s$ this is a quadratic equation, which is directly solved. We write $\mathcal{N}(\eps,s) = n_2 s^2 + n_1 s + n_0$ and find
\begin{align}
    s^*(\eps) &=  \frac{-n_1+\sqrt{n_1^2-4n_0n_2}}{2n_2} \text{.}
\end{align}
For model I, this can be formally inverted by means of Lambert's W-function to give $M_0(\eps)=-s^* -\mathcal{W}_{-1}(-s^*\mathrm{e}^{-s^*})$. In the dilute limit, we find $s=1$ for all models and therefore a stability boundary of the long-wave mode of $\eps^*=4/13$. While we are aware that the specific numerical value is closure-dependent, we can use it to describe the vanishing of $M_0$ near the boundary. By virtue of the implicit function theorem, we can write $d M_0 / d\eps = -\partial_\eps \mathcal{N}/(s'(M) \partial_s \mathcal{N})$. Evaluated at $M=0, s=1, \eps=4/13$, we find $d M_0 / d\eps = -2197/62$ and therefore $M_0(\eps) \approx 2197/62 \cdot (4/13-\eps)$.   For high density, we find that $s$ is small in the non-additive model and $\mathcal{N} \approx 4s^2 -4\eps$ for small $\eps$, so that $\eps^*\approx M^2 \mathrm{e}^{-2M}$ in the dense limit. Physically, this means that the unstable window is asymptotically small in this limit. 
\begin{figure}[bt]
\includegraphics[width=.62\linewidth]{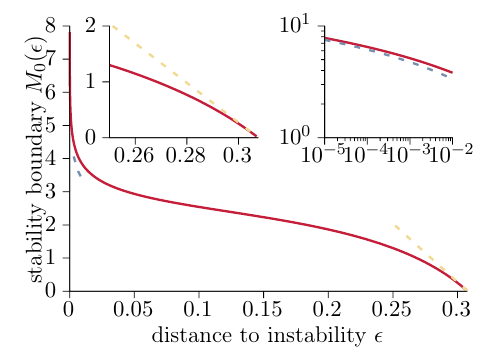}
\caption{
Stability boundary $M_0(\eps)$ as inferred in the long-wavelength limit from mean-field theory. For small epsilon, expansion of the slowly converging Lambert-W-function gives $M_0 \approx 13\sqrt{\eps}/8-\eps-\log{(\eps)}/2+\log(13\sqrt{\eps}/8-\eps-\log{\eps}/2)$ (blue dashed line), whereas the linear asymptotic at large $\eps$ is given in main text (yellow dashed line). The insets show zoom-ins into the respective extremal regions.
\label{fig:m0eps}}
\end{figure}

We now try to solve the characteristic equation witout resorting to small $k$ expansions. There are some conceptual similarities to a prior treatment of the discrete Vicsek model~\cite{Ihle2015}. At the onset of instability, we have one mode with $\mathrm{Re}(\overline{\omega})=0$ or $\overline{\omega}= i \Omega$ with $\Omega \in \mathbb{R}$. If we use this in the characteristic equation, we get a complex equation $p_{\mathsf{M}}(\Omega)=0$. We can separately consider the real and imaginary part of this equation, giving:
\begin{align}
 0=\operatorname{Re}\,p_{\mathsf{M}}(\Omega)={}&-(1-\eps)\bigl(5-\overline W\bigr)\Omega^{\,2}
 -\frac12\,\beta\,\overline k\,[3+2\overline W-2(1-s)(1-\eps)\overline W]\Omega
 \nonumber\\
 &+2(1-\eps)\,\overline k^{\,2}[1-\eps(1-s)\overline W],
 \\
 0=\operatorname{Im}\,p_{\mathsf{M}}(\Omega)={}&-\Omega^{\,3}
 +\Bigl\{4(1-\eps)[1-(1-2\eps)\overline W]+\frac34\,\overline k^{\,2}\Bigr\}\Omega\\
 & +4\beta\,\overline k\,(1-\eps)[1-(1-s)(1-2\eps)\overline W].
\end{align}

These are two polynomials in $\Omega$ that must have the same root, thus we can eliminate $\Omega$ by using the resultant. We employed \textsc{Mathematica} to compute the relevant $6\times 6$ determinant. This gives a lengthy expression, but importantly it is an equation of the form (non-vanishing pre-factor dropped)
\begin{align}
\overline{k}^2 ( c_4 \overline{k}^4 + c_2 \overline{k}^2 + c_0) &= 0
\end{align}
The coefficients $c_4, c_2, c_0$ are dependent on $\overline{k}$ by way of $\overline{W}$. However, we can expand $\overline{W}=-\frac{\overline{k}^6 \overline{R}^6}{9216}+\frac{\overline{k}^4 \overline{R}^4}{192}-\frac{\overline{k}^2 \overline{R}^2}{8}+1$ and expand the coefficients to the same order. The structure of the equation is conserved under this expansion if we truncate at order $\mathcal{O}(\overline{k}^6)$. Using $u=s-1$, we find
\begin{align}
 &c_0=-2048\,\eps(1-\eps)^3[4-13\eps+u\bigl(8-31\eps+24\eps^2\bigr)
 +2(1-\eps)(1-2\eps)(2-5\eps)u^2],\\
 \begin{split}
 &c_2={-}8\eps(1{-}\eps)[56+169\eps+u\bigl(168+203\eps{-}396\eps^2\bigr)
 +2(1{-}\eps)\bigl(24+209\eps{-}324\eps^2\bigr)u^2
\\&
 +4\eps(1-\eps)^2(41-76\eps)u^3+8\eps(1-\eps)^3(1-2\eps)u^4] +128\,\overline R^{\,2}\eps(1-\eps)^3 \times
\\&
 [7-15\eps+u\bigl(11-41\eps+32\eps^2\bigr)
 +6(1{-}\eps)(1{-}2\eps)(2{-}5\eps)u^2],\end{split}\\
 \begin{split}
 &c_4=(1+\eps u)[8-83\eps-92\eps(1-\eps)u+4\eps(1-\eps)(11\eps-3)u^2]+\overline R^{\,2}(1-\eps)\times
 \\&
 [2\bigl(16-17\eps+141\eps^2\bigr)+\eps u\bigl(144+595\eps-784\eps^2\bigr)
 +8\eps(1-\eps)\bigl(11+114\eps-177\eps^2\bigr)u^2
 \\& +4\eps^2(1-\eps)^2(121-224\eps)u^3+32\eps^2(1-\eps)^3(1-2\eps)u^4]+\frac23\,\overline R^{\,4}(1-\eps)^3\times
 \\&
 [48-176\eps+111\eps^2+\eps u\bigl(44-203\eps+152\eps^2\bigr)
 -54\eps(1-\eps)(1-2\eps)(2-5\eps)u^2].\end{split}
\end{align}

From the structure we find that the finite-$\overline k$ threshold $\overline{k}^*$, i.e. the upper boundary of the unstable region, is given as
\begin{equation}
 \overline{k}^{*2}=\frac{-c_2+\sqrt{c_2^2-4c_4c_0}}{2c_4}, \quad
 L^*=\frac{2\pi v_0}{D_r^c\overline{k}^*}.
\end{equation}
We used $u$ to express the coefficients compactly, but this obscures the important observation that $c_0 = -2048 \eps (1-\eps)^3 \mathcal{N}(\eps,s)$. If we approach the stability boundary, $c_0$ is small and $\overline{k}^{*2} \approx - c_0/c_2$. We can expand $\mathcal{N}$ in $M$ around the stability border $M_0$, to find $c_0 \approx \tilde{c}_0 (M_0-M)$ and because $c_2$ is finite at the boundary, we find
\begin{equation}
\overline{k}^* \propto (M_0-M)^{1/2} \text{.}
\end{equation}
This specific result only requires that there is a linear coefficient in the expansion, which is the case for non-additive models, but not for the additive ones. This is in line with the numerical findings.

\end{document}